\documentclass[11pt,letterpaper]{article}
\usepackage[margin=1.03in,top=0.96in,bottom=1in,footskip=27pt]{geometry}
\usepackage[T1]{fontenc}
\usepackage[utf8]{inputenc}
\usepackage{lmodern,amsmath,amsthm,amssymb,booktabs,microtype}
\usepackage{colortbl}
\usepackage{enumitem,caption,xcolor,tikz}
\usetikzlibrary{arrows.meta,positioning}
\definecolor{ink}{HTML}{19374C}
\definecolor{blue}{HTML}{155B7F}
\definecolor{green}{HTML}{00675E}
\definecolor{pale}{HTML}{EFF5F7}
\definecolor{faint}{HTML}{A3AFB6}
\usepackage[colorlinks=true,citecolor=blue,linkcolor=blue,urlcolor=blue,
  pdftitle={Polylogarithmic Approximation for Directed Steiner Tree Implies Faster 3-SAT},
  pdfauthor={Yossi Azar, Debmalya Panigrahi, Or Vardi}]{hyperref}
\usepackage{cleveref}
\hypersetup{bookmarksnumbered=true}
\setlist{leftmargin=1.8em,topsep=4pt,itemsep=3pt,parsep=0pt}
\newtheorem{theorem}{Theorem}
\newtheorem{lemma}[theorem]{Lemma}
\newtheorem{claim}[theorem]{Claim}
\newtheorem{corollary}[theorem]
{Corollary}
\theoremstyle{definition}
\newtheorem{definition}{Definition}

\newcommand{\doi}[1]{\href{https://doi.org/#1}{\textup{doi:}\nolinkurl{#1}}}

\begin{document}
\setlength{\abovedisplayskip}{7pt plus 2pt minus 1pt}
\setlength{\belowdisplayskip}{7pt plus 2pt minus 1pt}
\setlength{\abovedisplayshortskip}{3pt}
\setlength{\belowdisplayshortskip}{5pt}
\begin{center}
{\LARGE\bfseries 
Approximation Barriers for Directed Steiner Tree, Santa Claus, and Unrelated Machine Makespan
\par}
\vspace{11pt}
{\large Yossi Azar\hspace{2em}Debmalya Panigrahi\hspace{2em}Or Vardi\par}
\vspace{6pt}
December 2026
\end{center}
\begin{abstract}
We resolve three longstanding questions in approximation
algorithms under the Almost-Exponential Time Hypothesis
(Almost-ETH).

We show that neither Directed Steiner Tree nor the
Santa Claus problem with general additive valuations
admits a polynomial-time polylogarithmic approximation.
We further show that, for every constant $\epsilon>0$,
minimizing makespan on unrelated parallel machines
admits no polynomial-time $(2-\epsilon)$-approximation,
establishing the optimality of the classical
$2$-approximation of Lenstra, Shmoys, and Tardos
up to any fixed constant improvement.

Our main technical contribution is a reduction from 3-SAT that yields a superpolylogarithmic approximation gap for Directed Steiner Tree on layered graphs. The construction uses short parity labels inspired by private information retrieval, allowing paths that encode different partial assignments to merge. We also give a polynomial-time reduction from Directed Steiner Tree to Max-Min Degree Arborescence. Together with known reductions, it transfers the hardness of Directed Steiner Tree to Santa Claus and makespan minimization on unrelated parallel machines.

\end{abstract}

\section{Introduction}
\label{sec:introduction}

Three of the central problems in approximation algorithms
arise in network design, fair allocation, and scheduling.
Despite decades of research, fundamental questions about
the approximability of each of these problems remain open.

Directed Steiner Tree is one of the most fundamental
problems in network design. Its goal is to connect a root
to a prescribed set of terminals in a directed graph at
minimum cost. The problem captures Set Cover already on
graphs of depth two, and allows for increasingly complex
forms of cost sharing as the depth grows.

The Santa Claus problem is a central problem in fair
division, where the goal is to allocate indivisible goods
among players so as to maximize the minimum value received
by any player. It captures the basic challenge of achieving
fairness when different players may have entirely different
valuations for the same goods.

Despite their different origins, the two problems exhibit
a remarkably similar gap between polynomial-time and
quasi-polynomial-time approximation algorithms.
For both problems, polynomial-time algorithms achieve
an $O(n^\epsilon)$-approximation for every fixed
$\epsilon>0$, whereas quasi-polynomial-time algorithms
achieve polylogarithmic approximation
guarantees~\cite{CC+99,CCK09,GLL23,GN22}.
Whether either problem admits a polynomial-time
polylogarithmic approximation has remained a longstanding
open question.

A closely related question arises in makespan minimization on unrelated parallel machines, a classical problem in scheduling theory. The problem models load balancing in heterogeneous systems, where each job’s processing time may vary arbitrarily across machines. The goal is to assign each job to a machine so as to minimize the maximum machine load.
In 1990, Lenstra, Shmoys, and Tardos~\cite{LST90}
gave a polynomial-time $2$-approximation.
Whether this guarantee can be improved by any fixed
constant has remained open for more than three decades.

Bamas et al.~\cite{BLMRS24} recently established a formal
connection between scheduling and fair allocation, showing
that any fixed improvement over the factor of two for
makespan would imply a constant-factor approximation for
Santa Claus.

In this paper, we establish a connection between both
problems and Directed Steiner Tree. Through this connection,
a single hardness construction for Directed Steiner Tree
allows us to resolve all three open questions under the
Almost-Exponential Time Hypothesis (Almost-ETH).

\subsection{Our Results}
\label{sec:our-results}

We resolve the approximability of all three problems under the
Almost-Exponential Time Hypothesis (Almost-ETH), which rules out
algorithms that solve 3-SAT on $n$ variables in time
$2^{O(n^{1-\delta})}$, up to polynomial factors in the input
length, for any constant $\delta>0$.

\begin{theorem}\label{thm:main}
    Under deterministic Almost-ETH, the following hardness results
    hold for deterministic polynomial-time algorithms. Under
    randomized Almost-ETH, they also hold for randomized
    polynomial-time algorithms.
    \begin{enumerate}
        \item Directed Steiner Tree admits no
        polylogarithmic approximation.

        \item The Santa Claus problem admits no
        polylogarithmic approximation.

        \item For every constant $\epsilon>0$,
        minimizing makespan on unrelated parallel
        machines admits no $(2-\epsilon)$-approximation.
    \end{enumerate}
\end{theorem}

Together with the quasi-polynomial-time algorithms
of~\cite{GLL23,GN22}, Theorem~\ref{thm:main}
establishes a separation between polynomial and
quasi-polynomial time for the approximability of
Directed Steiner Tree. It also rules out a
constant-factor approximation for Santa Claus
and establishes the optimality of the classical
$2$-approximation of Lenstra, Shmoys, and
Tardos~\cite{LST90} among constant approximation
guarantees.

Our hardness results hold even under the following
restrictions.
\begin{itemize}
    \item \textbf{Directed Steiner Tree.}
    The input is a layered directed graph.

    \item \textbf{Santa Claus.}
    There are at most two distinct positive item values.

    \item \textbf{Scheduling on unrelated machines.}
    There are at most two distinct finite processing times.
\end{itemize}

\paragraph{The tradeoff between running time and
approximation.}
Our hardness results persist even if we allow
both substantially longer running times and
weaker approximation guarantees.

\begin{theorem}\label{thm:stronger-results}
    Assuming Almost-ETH, there exists a constant
    $c>0$ such that the following statements hold
    for algorithms running in time
    $N^{(\log N)^c}$, where $N$ denotes the
    encoding size of the input.
    \begin{enumerate}
        \item Neither Directed Steiner Tree nor
        Santa Claus admits a
        $2^{(\log N)^c}$-approximation.

        \item Minimizing makespan on unrelated
        parallel machines admits no
        $(2-2^{-(\log N)^c})$-approximation.
    \end{enumerate}
\end{theorem}

We establish the full tradeoff between running
time and approximation ratio in
Appendix~\ref{sec:tradeoff}.

\subsection{Overview of the reductions}
\label{sec:connection}

\subsubsection{From 3-SAT to Directed Steiner Tree}

Starting from 3-SAT, we use sparsification and the PCP theorem to
obtain bounded-occurrence gap instances. For each such instance, we
construct a layered Directed Steiner Tree instance. Paths encode
assignments one block of variables at a time. Short parity labels,
inspired by private information retrieval, allow paths encoding
different partial assignments to merge while limiting the number of
terminals that a low-cost tree can reach in the soundness case.

For a gap instance with $m$ clauses, the construction yields an
approximation gap of $2^{\Omega(\sqrt{m})}$, with encoding size and
construction time at most $2^{O(m^{9/10}\log m)}$. Under Almost-ETH,
this rules out a polynomial-time approximation within
\[
    2^{c(\log N/\log\log N)^{5/9}}
\]
for some constant $c>0$, where $N$ is the encoding size of the
Directed Steiner Tree instance.

\subsubsection{From Directed Steiner Tree to MMDA}

In the single-source layered version of Max-Min Degree Arborescence
(MMDA), the input is a directed graph with layers $0,\ldots,h$, a
single root in layer $0$, and edges directed from each layer to the
next. The objective is to find a directed tree rooted at the source
that maximizes the minimum number of children of any vertex of the
tree before the last layer.

Bamas~\cite[Section~6, Question~3]{Bam25} asked whether there exists
a formal relationship between Directed Steiner Tree and MMDA,
drawing an analogy with the classical reduction from Set Cover to
Maximum Coverage. The following reduction answers this question.

\begin{theorem}\label{thm:dst-to-mmda}
    Let $K\geq 2$ and $1\leq h\leq\lceil\log_2 K\rceil$.
    A $\rho$-approximation for single-source layered MMDA of depth
    $h$, where $\rho\geq 2$, yields an approximation algorithm for
    Directed Steiner Tree with $K$ terminals achieving approximation
    ratio
    \[
        O\!\left(hK^{1/h}\rho^{h-1}\right).
    \]
    The reduction makes polynomially many calls to the MMDA
    algorithm on instances of polynomial size, with polynomial
    degrees independent of $h$.
\end{theorem}

Choosing $h$ to balance the factors $K^{1/h}$ and $\rho^{h-1}$
shows that a polynomial-time polylogarithmic approximation for MMDA
would give a polynomial-time
$2^{O(\sqrt{\log N\,\log\log N})}$-approximation for Directed
Steiner Tree. This ratio is smaller than the gap above, so the
hardness transfers to MMDA.

\subsubsection{From MMDA to Santa Claus and unrelated machine scheduling}

For $\rho\geq 2$, the known reductions~\cite{BR23,BLMRS24}
turn a $\rho$-approximation for Santa Claus or a
$(2-1/\rho)$-approximation for unrelated machine makespan into a
$\rho$-approximation for MMDA. These reductions use valuations in
$\{0,1,q\}$ and processing times in $\{1,q,\infty\}$, where $q$
is an instance-dependent degree parameter. The hardness of MMDA
therefore gives the two remaining lower bounds in
Theorem~\ref{thm:main}.

\subsection{Techniques}

\subsubsection{Hardness of Directed Steiner Tree}

Given a $3$-CNF formula, create a terminal for every ordered
list of $t$ clauses, with repetitions allowed. Connect the
root to each truth assignment at cost one and each assignment
to the lists it satisfies at cost zero. If every assignment
violates at least a $\delta$ fraction of the clauses, a unit
of cost reaches at most a $(1-\delta)^t$ fraction of the lists.

To avoid enumerating full assignments, we partition the
variables into $d$ sets and assign one set per stage along
a path. Between stages we branch over short descriptions
of the current assignment. Paths with the same sequence
of descriptions merge.

Consider a tree that starts with one assignment to the
first set and extends every branch by one assignment to
the next set. We scale edge costs so that each stage costs
one, whether these assignments agree or differ. Thus a tree
of cost $d$ may represent exponentially many assignments,
and the union of the lists they satisfy may cover every
terminal.

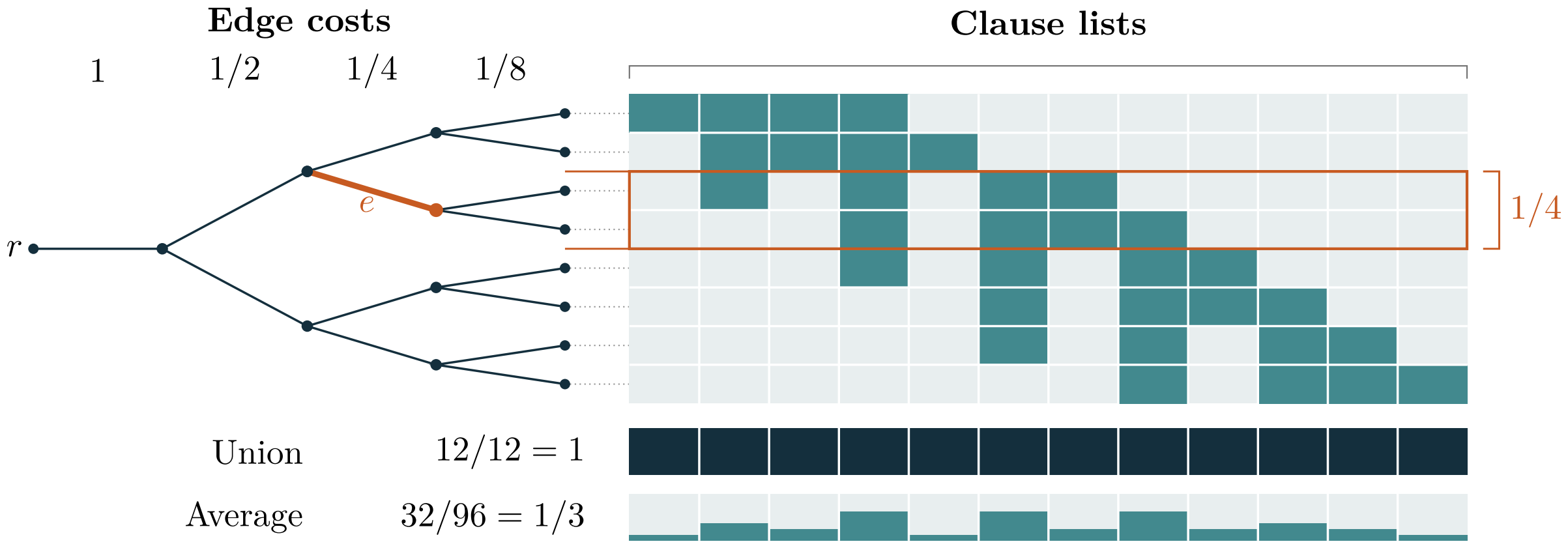
\begin{figure}[!htbp]
\centering
\begin{tikzpicture}[
    x=.01\linewidth,y=1.02em,font=\small,
    every node/.style={inner sep=1pt},
    covHead/.style={font=\small\bfseries},
    covEdge/.style={draw=covInk,line width=.65pt,line cap=round}]
  \definecolor{covInk}{HTML}{142F3D}
  \definecolor{covFill}{HTML}{42898E}
  \definecolor{covPale}{HTML}{E8EEEF}
  \definecolor{covEdgeMark}{HTML}{C75A21}

  \node[covHead] at (18.5,9.85) {Edge costs};
  \foreach \pos/\price in {6/1,14.5/{1/2},23/{1/4},31/{1/8}}
    \node at (\pos,8.6) {$\price$};
  \node[anchor=east] at (1.6,4) {$r$};
  \draw[covEdge] (2,4)--(10,4);
  \fill[covInk] (2,4) circle[radius=1.5pt];
  \foreach \xx/\yy/\nextx/\rise in {
      10/4/19/2,19/6/27/1,19/2/27/1,
      27/7/35/.5,27/5/35/.5,27/3/35/.5,27/1/35/.5}{
    \draw[covEdge] (\nextx,\yy+\rise)--(\xx,\yy)--(\nextx,\yy-\rise);
    \fill[covInk] (\xx,\yy) circle[radius=1.65pt];
  }
  \foreach \row in {0,...,7}{
    \draw[black!42,densely dotted] (35,\row+.5)--(39,\row+.5);
    \fill[covInk] (35,\row+.5) circle[radius=1.5pt];
  }

  \draw[covEdgeMark,line width=1.7pt] (19,6)--(27,5);
  \fill[covInk] (19,6) circle[radius=1.65pt];
  \fill[covEdgeMark] (27,5) circle[radius=2pt];
  \node[text=covEdgeMark,below=1pt] at (22.7,5.54) {$e$};

  \node[covHead] at (65,9.85) {Clause lists};
  \draw[black!55,line width=.4pt]
      (39,8.4)--(39,8.73)--(91,8.73)--(91,8.4);
  \begin{scope}[shift={(39,0)},x=.0433333\linewidth]
    \fill[covPale] (0,0) rectangle (12,8);
    \fill[covPale] (0,-3.55) rectangle (12,-2.35);
    \foreach \col/\rows in {
        0/{7},1/{7,6,5},2/{7,6},3/{7,6,5,4,3},4/{6},
        5/{5,4,3,2,1},6/{5,4},7/{4,3,2,1,0},8/{3,2},
        9/{2,1,0},10/{1,0},11/{0}}{
      \foreach \row [count=\hits] in \rows {
        \ifnum\hits=1\relax
          \fill[covInk] (\col,-1.85) rectangle ++(1,1.2);
        \fi
        \fill[covFill] (\col,\row) rectangle ++(1,1);
        \fill[covFill] (\col,-3.55) rectangle ++(1,.15*\hits);
      }
    }
    \foreach \i in {1,...,11}
      \draw[white,line width=.65pt] (\i,-3.55)--(\i,8);
    \foreach \i in {1,...,7}
      \draw[white,line width=.65pt] (0,\i)--(12,\i);
  \end{scope}

  \draw[covEdgeMark,line width=.8pt] (39,4) rectangle (91,6);
  \draw[covEdgeMark,line width=.55pt] (35,4)--(39,4) (35,6)--(39,6)
      (92,6)--(93,6)--(93,4)--(92,4);
  \ifdim\linewidth<340pt
    \node[text=covEdgeMark,font=\footnotesize,anchor=west] at (93,5) {$\frac{1}{4}$};
  \else
    \node[text=covEdgeMark,anchor=west] at (93.4,5) {$1/4$};
  \fi

  \ifdim\linewidth<340pt
    \node[anchor=west] at (0,-1.25) {Union};
    \node[anchor=west] at (0,-2.95) {Average};
    \node[anchor=east] at (36.5,-1.25) {$1$};
    \node[anchor=east] at (36.5,-2.95) {$1/3$};
  \else
    \node[anchor=east] at (19,-1.25) {Union};
    \node[anchor=east] at (19,-2.95) {Average};
    \node[anchor=east] at (36.5,-1.25) {$12/12=1$};
    \node[anchor=east] at (36.5,-2.95) {$32/96=1/3$};
  \fi
\end{tikzpicture}
\caption{Each row marks the lists satisfied by the
assignment along one path. In the first column,
only the top path satisfies the list. The union
counts it in full, whereas our goal is to reach
only $1/8$ of its copies. The two highlighted rows
account for $1/4$ of each list's copies, matching
the cost of $e$.}
\label{fig:dst-tree-coverage}
\end{figure}

Our idea is to replace this union by an \emph{average}.
We give each list the same number of copies and divide
them evenly among the branches, independently at each stage (See \cref{fig:dst-tree-coverage}).
A uniformly random copy of \emph{any} list then determines
a uniformly random path through this tree. We could therefore
sample the assignment \emph{before seeing the list}.
Ideally, a copy would be reachable precisely when the
assignment on its path satisfies its list.

\paragraph{Recovering a variable.}
Fix an assignment $X$ at one stage. Another assignment
sharing a description may disagree with $X$ on a variable
$x$. How can we read $X(x)$ while keeping the distribution
over branches independent of $x$?

We use two-server private information retrieval
(PIR)~\cite{CGKS98,WY07}. Both servers hold $X$.
Each $x$ defines a bijection pairing their queries $y$
and $y'$. Using $x$, we compute a bit $b_X(y)$ from the
parities in the answer to $y$ so that $b_X(y)\oplus b_X(y')=X(x)$.

For one occurrence of $x$, a branch stores a query and
its answer in $O(|X|^{1/3})$ bits. Pairing each terminal
query $y$ with the branch for $y'$ distributes copies
evenly for every $x$. But a terminal must serve all
assignments, so it cannot supply $b_X(y)$.

We create two copies for each $y$, one for each possible
value $\beta$ of $b_X(y)$. The branch for $y'$ permits
only $\beta\oplus b_X(y')$ as the value of $x$. This gives
$X(x)$ on exactly one copy.

The branch for $y$ itself can check whether $\beta=b_X(y)$.
If $\beta$ is wrong, we let this branch permit \emph{both}
values, and otherwise neither. All remaining branches
permit neither value. We have made $X(x)$ available on
\emph{every} copy by adding it precisely where the paired
branch already permits $1-X(x)$.

For each $y$, the unique branch permitting $X(x)$ is $y'$
on one copy and $y$ on the other. By the bijection, every
branch receives two copies. Which copies it receives depends
on $X$, even though the graph is fixed.

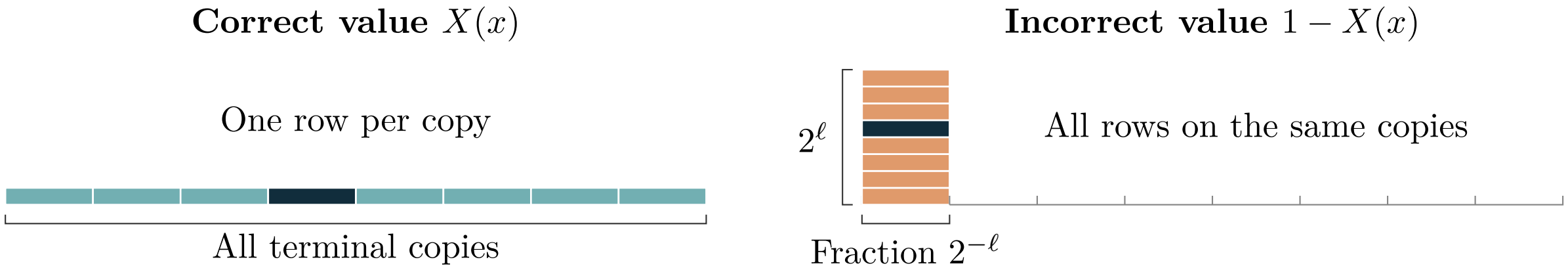
\begin{figure}[!htbp]
\centering
  \begin{tikzpicture}[
      x=.03\linewidth, y=1cm, font=\small,
      every node/.style={inner sep=1pt},
      dstBracket/.style={draw=black!80,line width=.4pt},
      dstGuide/.style={draw=black!48,line width=.4pt},
      dstRow/.style={draw=white,line width=.5pt},
      dstHead/.style={font=\small\bfseries}]
    \definecolor{dstLeft}{HTML}{72AFB2}
    \definecolor{dstRight}{HTML}{E09A6B}
    \definecolor{dstFocus}{HTML}{112D3C}

    \foreach \i in {0,...,7}{
        \draw[dstGuide] (17.6+1.8*\i,0) -- ++(0,.09);
        \path[dstRow,fill=dstLeft] (1.8*\i,0) rectangle ++(1.8,.17);
        \path[dstRow,fill=dstRight] (17.6,.17*\i) rectangle ++(1.8,.17);
    }
    \draw[dstGuide] (19.4,0) -- (32,0) -- (32,.09);
    \path[dstRow,fill=dstFocus] (5.4,0) rectangle ++(1.8,.17);
    \path[dstRow,fill=dstFocus] (17.6,.68) rectangle ++(1.8,.17);

    \draw[dstBracket] (0,-.10) -- (0,-.19) -- (14.4,-.19) -- (14.4,-.10);
    \draw[dstBracket] (17.6,-.10) -- (17.6,-.19) -- (19.4,-.19) -- (19.4,-.10);
    \draw[dstBracket] (17.41,0) -- (17.20,0) -- (17.20,1.36) -- (17.41,1.36);
    \node[anchor=east] at (17.00,.68) {$2^\ell$};

    \ifdim\linewidth<340pt
        \node[dstHead] at (7.2,1.82) {Correct bit $X(x)$};
        \node[dstHead] at (24.8,1.82) {Wrong bit $1-X(x)$};
        \node[align=center] at (7.2,.82) {One row\\per copy};
        \node[align=center] at (25.7,.82) {All rows on\\the same copies};
        \node[anchor=north] at (7.2,-.25) {All copies};
        \node[anchor=north] at (18.5,-.25) {$2^{-\ell}$ of the copies};
    \else
        \node[dstHead] at (7.2,1.82) {Correct value $X(x)$};
        \node[dstHead] at (24.8,1.82) {Incorrect value $1-X(x)$};
        \node at (7.2,.83) {One row per copy};
        \node at (25.7,.77) {All rows on the same copies};
        \node[anchor=north] at (7.2,-.25) {All terminal copies};
        \node[anchor=north] at (18.5,-.25) {Fraction $2^{-\ell}$};
    \fi
  \end{tikzpicture}%
\caption{Fix $X$ and the $\ell$ terminal queries for one occurrence of $x$.
Each rectangle marks the unique string of supplied bits on which a
label row permits the indicated value. The dark rectangles show the same row.}
\label{fig:dst-overlap}
\end{figure}

The full description, called a \emph{parity label}, is a
table of query-answer pairs. Each occurrence uses a row
of $\ell$ independent repetitions. A value must be permitted
in every entry of its row. Even when we consider \emph{all} labels consistent with $X$,
the incorrect value $1-X(x)$ is possible only when all $\ell$
supplied bits are wrong. This happens on exactly a $2^{-\ell}$
fraction of the copies (Figure~\ref{fig:dst-overlap}).

A path reaches a copy if every row permits some value
and each clause has a literal satisfied by a permitted
value. We read the last set directly. A satisfying assignment
thus reaches all copies at cost $d$.

In the soundness case, any fixed assignment satisfies almost
all clauses in only an exponentially small fraction of lists.
Every other list requires incorrect values in many distinct
rows, an exponentially unlikely event by independence. Since edge costs decrease in proportion to the
share of copies per branch, we can charge each reached terminal
to one edge on its path and show that a tree of cost $C$
reaches at most a $C\,2^{-\Omega(t)}$ fraction of the terminals.

\subsubsection{From Directed Steiner Tree to MMDA}
Following Charikar et al.~\cite{CC+99}, we repeatedly add a rooted
tree of low cost per newly reached terminal. We use MMDA to find such a tree.

Suppose a Steiner tree of cost $B$ reaches $k$ terminals. Even if
the tree is binary, we can give the root $k$ children by adding a
shortcut to each terminal. But the shortest paths realizing these
shortcuts may be edge-disjoint and cost nearly $kB$ in total.

We use the \emph{minimum} out-degree to control how many leaves share
the cost of each shortcut. For simplicity, let $k=q^h$. In a complete
$q$-ary tree of depth $h$, an edge out of the root serves $q^{h-1}$
leaves, whereas an edge into the last layer serves just one.

Our depth-$h$ graph has copies of every vertex in each intermediate
layer and two copies of each terminal in the last. We allow all
shortcuts up to a given cost between successive layers. How fast
can this bound decrease while still admitting a complete $q$-ary tree?

The depth-first tour of the Steiner tree has length $2B$. If $q$
vertices are first visited within a segment of length $D$, the segment
traverses the paths from their lowest common ancestor to them, possibly
in reverse. Thus each of the $q$ directed shortcuts costs at most $D$.

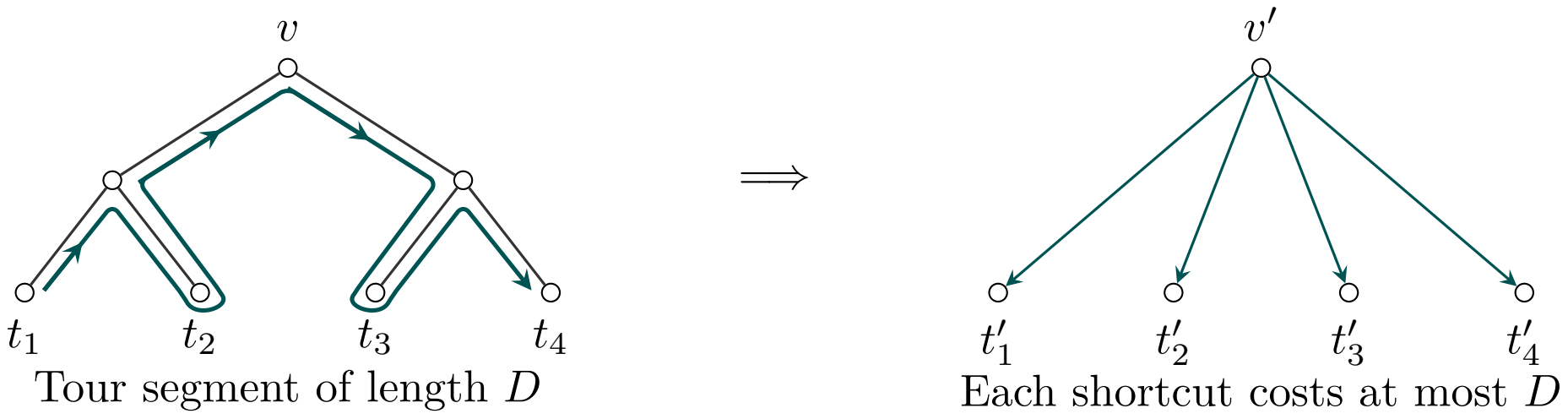
\begin{center}
\begin{tikzpicture}[
    x=.084\linewidth,y=.88cm,>=stealth,font=\small,
    vertex/.style={circle,draw,fill=white,inner sep=0pt,minimum size=4pt},
    tree/.style={draw=black!80,semithick},
    tour/.style={draw=teal!65!black,line width=.95pt,rounded corners=2pt},
    shortcut/.style={->,semithick,draw=teal!65!black}]
    \node[vertex,label=above:$v$] (v) at (0,2) {};
    \node[vertex,label=above:$v'$] (w) at (5.55,2) {};
    \foreach \i/\x in {1/-1,2/1}{
        \node[vertex] (u\i) at (\x,1) {};
        \draw[tree] (v) -- (u\i);
    }
    \foreach \i/\x/\j in {1/-1.5/1,2/-.5/1,3/.5/2,4/1.5/2}{
        \node[vertex,label=below:$t_{\i}$] (t\i) at (\x,0) {};
        \node[vertex,label=below:$t'_{\i}$] (s\i) at ({5.55+\x},0) {};
        \draw[tree] (u\j) -- (t\i);
        \draw[shortcut] (w) -- (s\i);
    }
    \draw[tour,->] (-1.39,.02) -- (-1,.78) -- (-.60,-.02)
        .. controls (-.52,-.23) and (-.33,-.13) .. (-.40,.04) -- (-.85,.98) -- (0,1.82)
        -- (.85,.98) -- (.40,.04)
        .. controls (.33,-.13) and (.52,-.23) .. (.60,-.02)
        -- (1,.78) -- (1.39,.02);
    \draw[tour,->] (-1.39,.02) -- (-1.17,.449);
    \draw[tour,->] (-.85,.98) -- (-.38,1.445);
    \draw[tour,->] (0,1.82) -- (.47,1.355);
    \node at (2.775,1) {$\Longrightarrow$};
    \node at (0,-.87) {Tour segment of length $D$};
    \node at (5.55,-.87) {Each shortcut costs at most $D$};
\end{tikzpicture}
\end{center}

We start with the terminal copies. For a layer with cost bound $D$,
we partition the tour into intervals of length $D$. Within each
interval we group the copies by first visit time into sets of $q$,
discarding the remainder. Each group gets a fresh copy of its lowest
common ancestor as parent. We repeat with the parents, using longer intervals.

If we can give every internal vertex $q$ children, a
$\rho$-approximation for MMDA guarantees at least $q/\rho$.
We start with a bound of $8B$ at the root and divide it by $2q/3$
at each step towards the leaves. For $\rho\geq 2$, this factor lies
\emph{between the two degrees}.

At depth $i$, we have $O((2q/3)^i)$ intervals for $q^i$ required
parents. Discarding fewer than $q$ children per interval thus loses
only an $O((2/3)^i)$ fraction of the terminal copies. We show that
at least half survive, enough for all $q^h$ leaves.

Conversely, we expand each MMDA edge into a shortest path and split
its cost among the leaves below it. Each edge out of the root serves
at least $(q/\rho)^{h-1}$ leaves. The bounds on successive charges to
a leaf decrease geometrically with ratio $(q/\rho)/(2q/3)=3/(2\rho)$.
With at most two leaves per terminal, the cost per distinct terminal
is $O(q\rho^{h-1})$ times $B/k$.

\subsection{Related Work}
\label{sec:related-work}

\paragraph{Directed Steiner Tree.}
Building on Zelikovsky's height reduction~\cite{Zel97},
Charikar et al.~\cite{CC+99} gave a polynomial-time
$O(K^\epsilon)$-approximation for every fixed $\epsilon>0$,
where $K$ is the number of terminals. We follow their greedy
strategy, using MMDA to find subtrees of low cost per
newly reached terminal.

Zelikovsky~\cite{Zel97} conjectured that a subpolynomial
approximation in polynomial time would imply
$\mathrm{P}=\mathrm{NP}$. Charikar et al.~\cite{CC+99}
saw their result as evidence that even a polylogarithmic
approximation might be possible in polynomial time.

Grandoni, Laekhanukit and Li~\cite{GLL23} gave a randomized
quasi-polynomial-time algorithm with approximation ratio
$O(\log^2 K/\log\log K)$. Ghuge and Nagarajan~\cite{GN22}
achieved the same ratio deterministically via Submodular
Tree Orienteering.

Halperin and Krauthgamer~\cite{HK03} ruled out a
$\log^{2-\epsilon} K$-approximation for every fixed
$\epsilon>0$, unless every problem in $\mathrm{NP}$ admits
a zero-error randomized quasi-polynomial-time algorithm.
Under stronger assumptions, including the Projection Games
Conjecture, Grandoni et al.~\cite{GLL23} showed that their
ratio is asymptotically optimal in quasi-polynomial time.

Both lower bounds come from Group Steiner Tree on trees.
The reduction orients the tree away from the root and
joins each group's members to a new terminal by zero-cost
edges. These instances admit a polylogarithmic approximation
in polynomial time~\cite{GKR00,CCGG98}.
Once two paths diverge, they can meet again only at a
terminal. In our construction, paths can merge at every
parity layer.

\paragraph{Santa Claus and MMDA.}
Bez\'akov\'a and Dani~\cite{BD05} proved that approximating
Santa Claus within any factor below $2$ is NP-hard.
For $n$ items, Chakrabarty, Chuzhoy and Khanna~\cite{CCK09}
gave an $O(n^\epsilon)$-approximation in polynomial time
for every fixed $\epsilon>0$ and a polylogarithmic
approximation in quasi-polynomial time.
Bamas, Li and Rohwedder~\cite{BLR26} gave a common rounding
framework for Santa Claus and Directed Steiner Tree.

Bateni, Charikar and Guruswami~\cite{BCG09} introduced
MMDA to study Santa Claus instances with values in
$\{0,1,\infty\}$ in which the player--item pairs of
value $\infty$ form a matching. Here $\infty$ denotes
a value sufficient to meet the target.
Bamas and Rohwedder~\cite{BR23} gave a quasi-polynomial-time
$\operatorname{poly}(\log\log n)$-approximation for MMDA
on $n$ vertices. Wenzheng Li~\cite{Li26} improved the
ratio to a constant in expected $n^{O(\log n)}$ time.

Using the integrality gap construction of Li and
Laekhanukit~\cite{LL22} for Directed Steiner Tree,
Bamas~\cite{Bam25} proved a polynomial integrality gap
for MMDA at depth three even after one round of
Sherali--Adams. He also asked whether the two problems
are related by a reduction and whether MMDA is hard under
ETH~\cite[Section~6, Questions~3 and~4]{Bam25}.
We reduce Directed Steiner Tree to MMDA
(Theorem~\ref{thm:dst-to-mmda}) and derive hardness
for MMDA under Almost-ETH.

\paragraph{Scheduling on unrelated machines.}
Lenstra, Shmoys and Tardos~\cite{LST90} gave a
$2$-approximation for makespan minimization and proved
that achieving a factor below $3/2$ is NP-hard.
Shchepin and Vakhania~\cite{SV05} improved the ratio
to $2-1/m$ for $m$ machines.

Bamas et al.~\cite{BLMRS24} showed that any constant
improvement over $2$ would imply a constant-factor
approximation for Santa Claus. For every fixed $\rho\geq 2$,
they proved that a $\rho$-approximation for two-value
Santa Claus is equivalent to a $(2-1/\rho)$-approximation
for two-value makespan minimization. For the latter
problem with $n$ jobs, they obtained approximation ratios
of $2-1/n^\epsilon$ in polynomial time for every fixed
$\epsilon>0$ and $2-1/\operatorname{polylog} n$ in
quasi-polynomial time.

\paragraph{Private information retrieval.}
We use the two-server PIR scheme of Chor et al.~\cite{CGKS98}
as presented by Beimel and Stahl~\cite[Figure~1]{BS07}.
Following the derivative method of Woodruff and
Yekhanin~\cite{WY07}, we can view the three parity
vectors as the partial derivatives of a cubic
polynomial over $\mathbb{F}_2$.

Each entry of a parity label stores one server's query
and answer. The terminal must serve all assignments, so
we create copies for both possible values of the bit we
need from the other answer. For each fixed assignment
and variable occurrence, every copy admits the correct
value, but only a small fraction admit the incorrect one.

\section{Preliminaries}
\label{sec:preliminaries}

\subsection{Problem Definitions}

\paragraph{Directed Steiner Tree.}
In the Directed Steiner Tree (DST) problem, we are given
a directed graph $G=(V,E)$ with nonnegative edge costs
$c:E\to\mathbb{R}_{\geq 0}$, a root $r\in V$, and a set
$T\subseteq V$ of $k$ terminals.
The goal is to find a minimum-cost subgraph of $G$ in
which every terminal is reachable from $r$.
The cost of a subgraph is the sum of the costs of its
edges, where each edge is paid for only once.
Equivalently, the goal is to find a minimum-cost
arborescence rooted at $r$ spanning all terminals.

\paragraph{Santa Claus.}
In the Santa Claus problem, also known as Max-Min Fair
Allocation, we are given a set $P$ of players and a set
$I$ of indivisible items. Each player $i\in P$ assigns
a nonnegative value $v_{ij}$ to each item $j\in I$.
Valuations are additive, so the value of a set of items
$S\subseteq I$ to player $i$ is
$v_i(S)=\sum_{j\in S}v_{ij}$.
The goal is to find an allocation of the items into
pairwise disjoint sets $(S_i)_{i\in P}$ maximizing
the minimum value received by any player, namely,
\[
    \max_{(S_i)_{i\in P}}
    \min_{i\in P} \sum_{j\in S_i} v_{ij}.
\]

\paragraph{Scheduling on unrelated machines.}
In the makespan minimization problem on unrelated
parallel machines, we are given a set $M$ of machines
and a set $J$ of jobs.
Each job $j\in J$ has a processing time
$p_{ij}\in\mathbb{R}_{\geq 0}\cup\{\infty\}$
on each machine $i\in M$.
A machine $i$ is eligible for job $j$ if $p_{ij}<\infty$.
A schedule assigns each job to exactly one eligible
machine. The load of a machine is the sum of the
processing times of the jobs assigned to it.
The goal is to find a schedule $\sigma:J\to M$
minimizing the maximum load over all machines,
called the makespan, namely,
\[
    \min_{\sigma:J\to M}
    \max_{i\in M} \sum_{j:\,\sigma(j)=i} p_{ij}.
\]

\paragraph{Max-Min Degree Arborescence.}
Throughout this paper, we consider the single-source
layered version of Max-Min Degree Arborescence (MMDA).
The input is a directed graph with $h+1$ layers,
numbered $0,\ldots,h$, where layer $0$ consists
of a single vertex $r$ and all edges go from one
layer to the next. We call $h$ the \emph{depth}
of the instance.

A \emph{$b$-tree} is an out-arborescence rooted
at $r$ in which every vertex of the tree before
the last layer has at least $b$ children.
The objective is to find a $b$-tree maximizing $b$.

Observe that we may always prune a $b$-tree so that
every vertex before the last layer has exactly $b$
children. The resulting tree contains exactly $b^i$
vertices in layer $i$ and, in particular, $b^h$
distinct leaves.

\paragraph{Reductions from MMDA.}
The following theorem combines the known reduction
from MMDA to Santa Claus~\cite{BCG09,BR23} with the
reduction from Santa Claus to makespan minimization
on unrelated machines~\cite{BLMRS24}.

\begin{theorem}
    \label{thm:mmda-reductions}
    For every $\rho\geq 2$, either of the following
    algorithms yields a $\rho$-approximation for
    single-source layered MMDA through a
    polynomial-time reduction.
    \begin{enumerate}
        \item A $\rho$-approximation for the
        Santa Claus problem, even when restricted
        to instances with at most two distinct
        positive item values.

        \item A $(2-1/\rho)$-approximation for
        makespan minimization on unrelated parallel
        machines, even when restricted to instances
        with at most two distinct finite processing
        times.
    \end{enumerate}
\end{theorem}

\subsection{Complexity Assumptions}

\paragraph{Almost-ETH.}
Our hardness results rely on the Almost-Exponential
Time Hypothesis (Almost-ETH), introduced by
Manurangsi~\cite{Man26}.
The hypothesis states that for every constant $\delta>0$,
there is no 
algorithm that solves
$3$-SAT on $n$ variables in time
\[
    2^{O(n^{1-\delta})}.
\]
We consider both deterministic and randomized versions of the hypothesis. Each yields hardness results for the corresponding class of algorithms.
Throughout the paper, we suppress polynomial factors
in the input size when stating running times for $3$-SAT.

\paragraph{The sparsification lemma.}
We use the following quantitative version of the
sparsification lemma of Impagliazzo, Paturi, and
Zane, as stated in~\cite[Lemma~11]{Man26}.
Given a $3$-CNF formula $\varphi$ on $n$ variables
and an integer $1\leq s\leq n$, there is a deterministic
algorithm running in time $2^{n/s}\cdot\mathrm{poly}(n)$
that produces a collection of at most
$2^{n/s}\cdot\mathrm{poly}(n)$ formulas
$\varphi_1,\ldots,\varphi_t$, each on $n$ variables
and with at most $O(ns^3)$ clauses, such that
$\varphi$ is satisfiable if and only if at least one
of the formulas $\varphi_1,\ldots,\varphi_t$ is
satisfiable.

An immediate consequence is that Almost-ETH can
equivalently be stated in terms of the number of
clauses rather than the number of variables
\cite[Lemma~4]{Man26}.

\paragraph{The PCP theorem.}
We use the following form of Dinur's PCP
theorem~\cite{Din07}, as stated in~\cite[Theorem~6]{Man26}.
There exist absolute constants $g\geq 2$ and
$\Delta>0$ and a deterministic polynomial-time reduction
that transforms a $3$-CNF formula $\varphi$ with $n$
clauses into a $3$-CNF formula $\psi$ with
$m=O(n\cdot\mathrm{polylog}\,n)$ clauses satisfying
the following properties.
\begin{itemize}
    \item \textbf{Completeness.}
    If $\varphi$ is satisfiable, then $\psi$ is
    satisfiable.

    \item \textbf{Soundness.}
    If $\varphi$ is unsatisfiable, then every truth
    assignment violates at least a $1/g$ fraction
    of the clauses of $\psi$.

    \item \textbf{Bounded occurrence.}
    Each variable of $\psi$ appears in at most
    $\Delta$ clauses.
\end{itemize}

Combining Almost-ETH with the sparsification lemma
and the PCP theorem, we obtain that for every constant
$\delta>0$, no 
algorithm running in time
$2^{O(m^{1-\delta})}$ can distinguish between the
completeness and soundness cases above, even when
each variable appears in a constant number of clauses.
This is the starting point of our reductions.

\section{Overview of the Directed Steiner Tree Construction}
\label{sec:main-reduction-overview}

In this section, we explain the main ideas behind
our reduction from bounded-occurrence gap $3$-SAT
to Directed Steiner Tree. We give the formal
construction in Section~\ref{sec:construction}.

Let $\varphi$ be a $3$-CNF formula with $n$ variables
and $m$ clauses. We partition the variables into $d$
sets of roughly equal size and construct terminals
from ordered lists of $t$ clauses. Both $d$ and $t$
will be polynomial in $m$. Increasing $d$
reduces the number of assignments to each set,
while increasing $t$ amplifies the approximation gap.

Our goal is to construct a directed acyclic graph
with the following properties.
\begin{itemize}
    \item If $\varphi$ is satisfiable, a tree of cost
    at most $d$ reaches all terminals from the root.

    \item If every assignment violates at least a
    $\delta$ fraction of the clauses, reaching any
    fraction $\alpha$ of the terminals from the root
    costs at least $\alpha\,2^{\Omega(t)}$.
\end{itemize}

We begin with a simple construction that achieves
both properties using one vertex for each of the
$2^n$ assignments. The main difficulty is to preserve
these guarantees, in particular the dependence on
$\alpha$, in a graph of subexponential size.

\subsection{A warm-up construction}
\label{sec:warmup}

\begin{figure}[htb]
\centering
\resizebox{\linewidth}{!}{%
\begin{tikzpicture}[
    x=8mm,y=1cm,>=stealth,
    title/.style={
        anchor=west,font=\small\bfseries},
    price/.style={
        anchor=west,font=\small\itshape,text=black!70},
    assignment/.style={
        draw,rounded corners=2pt,
        minimum width=10mm,
        minimum height=6mm,inner sep=2pt},
    paid/.style={->,semithick,draw=black!85},
    free/.style={->,thin,draw=teal!70!black},
    terminal/.style={
        draw,circle,inner sep=0pt,minimum size=2.2mm}]

    \node[title] at (-5,1.8)  {1. Root};
    \node[price] at (-5,.9)   {Cost $1$};
    \node[title] at (-5,0)    {2. Assignments};
    \node[price] at (-5,-1.05) {Cost $0$};
    \node[title] at (-5,-2.1) {3. Terminals};

    \node[draw,circle,minimum size=6mm]
        (r) at (7.5,1.8) {$r$};

    \node[assignment] (a10) at (0,0) {$10$};
    \node[assignment] (a00) at (3.75,0) {$00$};
    \node[assignment,draw=teal!70!black,fill=teal!8]
        (a11) at (7.5,0) {$11$};
    \node[assignment] (a01) at (15,0) {$01$};

    \foreach \v in {a10,a00,a11,a01}
        \draw[paid] (r) -- (\v);

    \foreach \s [count=\i from 0] in
        {1111,1112,1121,1122,1211,1212,1221,1222,
         2111,2112,2121,2122,2211,2212,2221,2222}{
        \node[terminal] (t\i) at (\i,-2.1) {};
        \node[below=1pt,font=\small]
            at (t\i.south) {$\s$};
        \draw[free] (a11) -- (t\i);
    }

    \draw[->] (a10) -- (t0);
    \draw[->] (a01) -- (t15);

\end{tikzpicture}%
}
\caption{The complete warm-up construction for
$C_1=(x_1)$ and $C_2=(x_2)$, with $t=4$.
Assignment $10$ sets $(x_1,x_2)=(1,0)$, and
terminal $1211$ represents $(C_1,C_2,C_1,C_1)$.
Assignment $10$ reaches only $1111$, whereas
$11$ reaches all sixteen terminals.}
\label{fig:dst-warmup}
\end{figure}
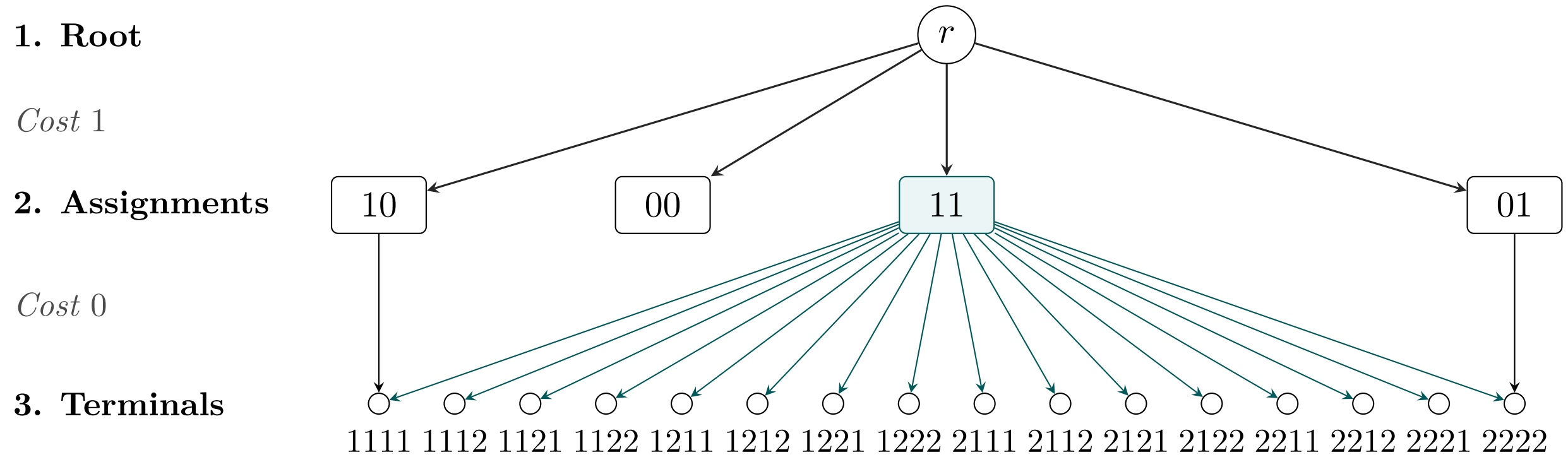

We construct a graph with three layers, as illustrated in
Figure~\ref{fig:dst-warmup}. The first layer consists of a root $r$.
In the second layer, create a vertex for each of the $2^n$
assignments to $\varphi$ and add an edge of cost one from $r$
to each such vertex.

In the third layer, create a terminal for every ordered list of
$t$ clauses of $\varphi$, allowing repetitions. Add a zero-cost
edge from an assignment to a terminal if and only if the assignment
satisfies every clause on its list.

If $\varphi$ is satisfiable, choose a satisfying assignment.
Its incoming edge and all its outgoing edges connect $r$ to every
terminal at a total cost of one.

Suppose instead that every assignment violates at least a $\delta$
fraction of the clauses. For any fixed assignment, each position
in the list has at most $(1-\delta)m$ choices of a satisfied clause.
Thus each unit-cost edge out of $r$ leads to at most
$((1-\delta)m)^t$ terminals. Reaching an $\alpha$ fraction of
the $m^t$ terminals therefore costs at least
\[
    \frac{\alpha m^t}{((1-\delta)m)^t}
    = \alpha(1-\delta)^{-t}
    = \alpha\,2^{\Omega(t)}.
\]
For $t=o(n/\log m)$, the terminal layer contains
only $m^t=2^{o(n)}$ vertices. The assignment layer,
however, contains $2^n$ vertices regardless of
the choice of $t$.

\subsection{From assignments to paths}
\label{sec:assignment-paths}

The warm-up construction requires a separate vertex
for each of the $2^n$ assignments. A directed acyclic
graph, however, can contain exponentially many paths
even when it has only polynomially many vertices.
This suggests representing each assignment by a path.

To reduce the size of the graph, paths representing
different assignments must share vertices. The question
is how much sharing we can allow while preserving
the guarantees of the warm-up construction.

\paragraph{Assigning the variables in stages.}
Partition the variables as evenly as possible into
$d$ sets. We construct a path for each full assignment
by assigning the variables one set at a time.

As a first step, replace the assignment layer of
the warm-up construction by a tree of depth $d$.
The root has one child for each assignment to the
first set. Each such child has one child for each
assignment to the second set, and so on. Each leaf
represents a full assignment and has the same
outgoing edges to the terminals as in the warm-up
construction.

Paths in this tree share an initial segment whenever
their assignments agree on the first few sets.
However, once two paths diverge, they never meet
again. In particular, the tree still has $2^n$ leaves.

To obtain a smaller graph, we would like to allow
paths to merge even after they diverge.

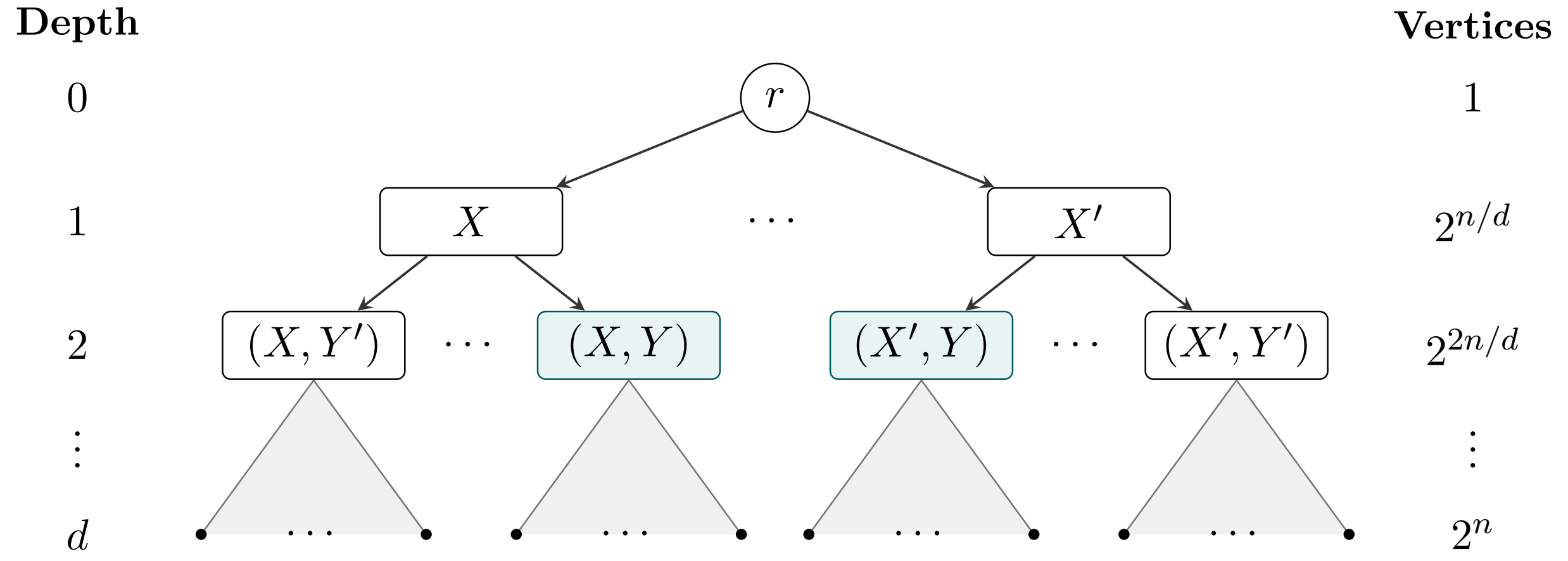
\begin{figure}[htb]
\centering
\resizebox{\linewidth}{!}{%
\begin{tikzpicture}[
    >=stealth,
    vertex/.style={
        draw,rounded corners=2pt,fill=white,
        minimum width=1.62cm,
        minimum height=6mm,inner sep=2pt},
    copy/.style={
        vertex,draw=teal!70!black,fill=teal!9},
    edge/.style={->,semithick,draw=black!80},
    head/.style={font=\small\bfseries}]

    \node[head] at (-6.2,.65) {Depth};
    \node[head] at (6.2,.65) {Vertices};

    \foreach \y/\d/\n in {
        0/0/1,
        -1.1/1/{2^{n/d}},
        -2.2/2/{2^{2n/d}},
        -3.02/{\vdots}/{\vdots},
        -3.88/d/{2^n}}{
        \node at (-6.2,\y) {$\d$};
        \node at (6.2,\y) {$\n$};
    }

    \node[draw,circle,minimum size=6mm]
        (r) at (0,0) {$r$};

    \node[vertex] (x)  at (-2.7,-1.1) {$X$};
    \node[vertex] (xp) at (2.7,-1.1) {$X'$};
    \node at (0,-1.1) {$\cdots$};

    \draw[edge] (r) -- (x);
    \draw[edge] (r) -- (xp);

    \node[vertex] (l)  at (-4.1,-2.2) {$(X,Y')$};
    \node[copy]   (ly) at (-1.3,-2.2) {$(X,Y)$};
    \node[copy]   (ry) at (1.3,-2.2) {$(X',Y)$};
    \node[vertex] (rr) at (4.1,-2.2) {$(X',Y')$};

    \foreach \v in {-2.7,2.7}
        \node at (\v,-2.2) {$\cdots$};

    \foreach \u/\v in {x/l,x/ly,xp/ry,xp/rr}
        \draw[edge] (\u) -- (\v);

    \foreach \v in {-4.1,-1.3,1.3,4.1}{
        \path[fill=black!6] (\v,-2.51)
            -- ++(-1,-1.37)
            -- ++(2,0) -- cycle;
        \foreach \s in {-1,1}{
            \draw[black!55] (\v,-2.51)
                -- ++(\s,-1.37);
            \fill (\v+\s,-3.88) circle (1.4pt);
        }
        \node at (\v,-3.88) {$\cdots$};
    }
\end{tikzpicture}%
}
\caption{The tree of partial assignments when the sets have equal size.
The shaded vertices are two copies of the same
assignment $Y$ to the second set, one below $X$ and one
below $X'$. Each triangle represents all completions
of the partial assignment above it.}
\label{fig:dst-assignment-tree}
\end{figure}

Although each set has only $2^{\lceil n/d\rceil}$
possible assignments, the tree still has $2^n$
leaves, one for each full assignment.

\paragraph{Merging paths.}
A natural way to reduce the size of the tree is to
merge vertices corresponding to the same assignment
to the current set. For example, consider the two
shaded vertices in Figure~\ref{fig:dst-assignment-tree}.
Since both assign $Y$ to the second set, we could
replace them by a single vertex representing $Y$,
with incoming edges from both $X$ and $X'$.

The difficulty is that these two vertices may have
different outgoing edges.

For example, take $d=2$ and consider the clause
\[
    C=(x_1\lor\neg x_5\lor x_6),
\]
where $x_1$ belongs to the first set and $x_5,x_6$
belong to the second. Suppose that $Y$ sets $x_5=1$
and $x_6=0$. Under this assignment, $C$ reduces to
the single literal $x_1$.

Now suppose that $X$ and $X'$ assign to $x_1$ the
values $1$ and $0$, respectively. For $t=4$, the
vertex $(X,Y)$ has an edge to the terminal
corresponding to $(C,C,C,C)$, whereas $(X',Y)$
does not. Merging the two vertices forces us to
either keep this edge for both assignments or
remove it for both.

We would like to allow $X$ and $X'$ to share
some copies of $Y$ while preserving the distinction
between the sets of terminals they can reach.

\subsection{Parity labels and terminal copies}

Consider again the assignments $X$ and $X'$ to the
first set and the assignment $Y$ to the second set.
As long as each of $X$ and $X'$ has access to a
single copy of $Y$, sharing this copy means reaching
exactly the same terminals through $Y$.

Our first idea is to give each assignment access to
several copies of $Y$. This allows $X$ and $X'$ to
share some of these copies while retaining access
to different terminals through the others.

To this end, we associate with each assignment to
the first set several short descriptions, called
\emph{parity labels}. We create one vertex for each
possible label and connect each assignment to all
its labels. From each label $\rho$, we add an edge
to a vertex $(\rho,Y)$ for every assignment $Y$
to the second set.

We now have one copy of $Y$ per possible parity
label, whereas the assignment tree had one copy
per assignment to the first set. We choose the
parameters so that the former is much smaller
than the latter.

There remains a difficulty. Suppose that $X$ and
$X'$ share a parity label $\rho$. Recall that
$(X,Y)$ satisfies $C$ while $(X',Y)$ does not.
If we add an edge from $(\rho,Y)$ to the terminal
for $(C,C,C,C)$, both assignments can reach it.

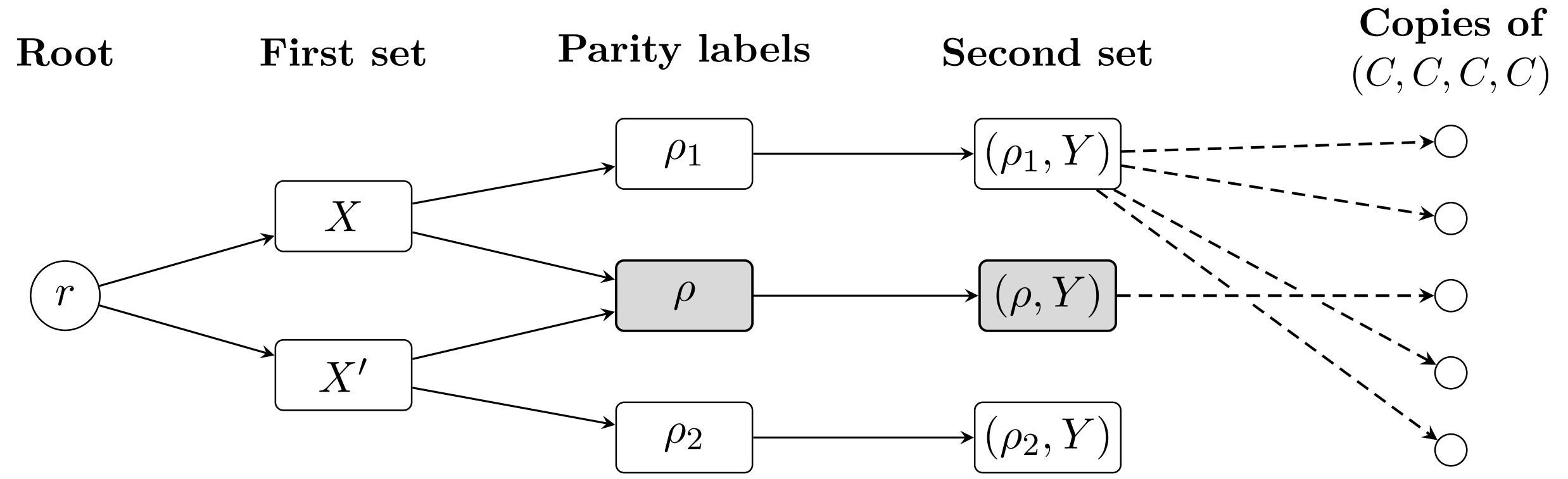
\begin{figure}[htb]
\centering
\resizebox{\linewidth}{!}{%
\begin{tikzpicture}[
    >=stealth,
    vertex/.style={
        draw,rounded corners=2pt,
        minimum width=1.2cm,
        minimum height=.62cm,inner sep=2pt},
    shared/.style={vertex,fill=black!15,semithick},
    fixed/.style={->,line width=.5pt},
    dependent/.style={->,line width=.65pt,
        dash pattern=on 3.4pt off 2pt},
    terminal/.style={
        circle,draw,inner sep=0pt,minimum size=2.8mm},
    heading/.style={
        font=\small\bfseries,align=center}]

    \node[heading] at (0,2.15) {Root};
    \node[heading] at (2.45,2.15) {First set};
    \node[heading] at (5.45,2.15) {Parity labels};
    \node[heading] at (8.65,2.15) {Second set};
    \node[heading] at (12.2,2.15) {Copies of\\$(C,C,C,C)$};

    \node[draw,circle,minimum size=6mm]
        (r) at (0,0) {$r$};
    \node[vertex] (x) at (2.45,.7) {$X$};
    \node[vertex] (xx) at (2.45,-.7) {$X'$};

    \node[vertex] (a) at (5.45,1.25) {$\rho_1$};
    \node[shared] (b) at (5.45,0) {$\rho$};
    \node[vertex] (c) at (5.45,-1.25) {$\rho_2$};

    \node[vertex] (ya) at (8.65,1.25) {$(\rho_1,Y)$};
    \node[shared] (yb) at (8.65,0) {$(\rho,Y)$};
    \node[vertex] (yc) at (8.65,-1.25) {$(\rho_2,Y)$};

    \foreach \i/\y in {1/1.36,2/.68,3/0,4/-.68,5/-1.36}
        \node[terminal] (t\i) at (12.2,\y) {};

    \foreach \u/\v in
        {r/x,r/xx,x/a,x/b,xx/b,xx/c,a/ya,b/yb,c/yc}
        \draw[fixed] (\u) -- (\v);

    \foreach \i in {1,2,4,5}
        \draw[dependent] (ya) -- (t\i);
    \draw[dependent,preaction={draw=white,solid,-,line width=3pt}]
        (yb) -- (t3);
\end{tikzpicture}%
}
\caption{Both $X$ and $X'$ reach the middle terminal via $(\rho,Y)$,
but only $X$ reaches the other four via $(\rho_1,Y)$.
Only the dashed edges depend on $\varphi$.}
\label{fig:dst-merge}
\end{figure}

Our second idea is to create many terminals for
each clause list. Each copy of $Y$ can now have
edges to a different subset of these terminals,
as illustrated in Figure~\ref{fig:dst-merge}.

In the figure, both assignments reach the middle
terminal through their shared copy of $Y$. The
other four terminals are reached through a copy
of $Y$ available only to $X$.

More generally, we want the copies of $Y$ available
to $X$ to reach, together, every terminal for this
list. We can afford to let the copies available to
$X'$ reach some of these terminals, provided that
even their union reaches only a small fraction
of them.

\subsection{The construction for $d$ sets}
\label{sec:general-construction}

For $d$ sets, we alternate $d$ assignment layers with
$d-1$ parity layers. Together with the root and the
terminal layer, this gives $2d+1$ layers.

\begin{figure}[htb]
\centering
\resizebox{.93\linewidth}{!}{%
\begin{tikzpicture}[
    >=stealth,
    vertex/.style={
        draw,rounded corners=2pt,
        minimum width=3.5cm,minimum height=7.3mm,
        inner xsep=4pt,inner ysep=1pt},
    heading/.style={
        font=\small\bfseries,anchor=base}]

    \node[heading] at (-4.9,1.16) {Assignment layer $j$};
    \node[heading] at (0,1.16) {Parity layer $j$};
    \node[heading] at (4.9,1.16) {Assignment layer $j+1$};

    \node[vertex] (x) at (-4.9,.53)
        {$(\rho_1,\ldots,\rho_{j-1},X_j)$};
    \node[vertex] (xx) at (-4.9,-.53)
        {$(\rho_1,\ldots,\rho_{j-1},X'_j)$};

    \node[vertex,minimum width=2.45cm,fill=black!15]
        (p) at (0,0)
        {$(\rho_1,\ldots,\rho_j)$};

    \node[vertex] (y) at (4.9,.53)
        {$(\rho_1,\ldots,\rho_j,X_{j+1})$};
    \node[vertex] (yy) at (4.9,-.53)
        {$(\rho_1,\ldots,\rho_j,X'_{j+1})$};

    \foreach \u/\v in {x/p,xx/p,p/y,p/yy}
        \draw[->,line width=.5pt] (\u) -- (\v);

\end{tikzpicture}%
}
\caption{The paths through $X_j$ and $X'_j$ meet at the
shaded vertex because they choose the same label $\rho_j$
and agree on all $j-1$ earlier labels.}
\label{fig:dst-transition}
\end{figure}
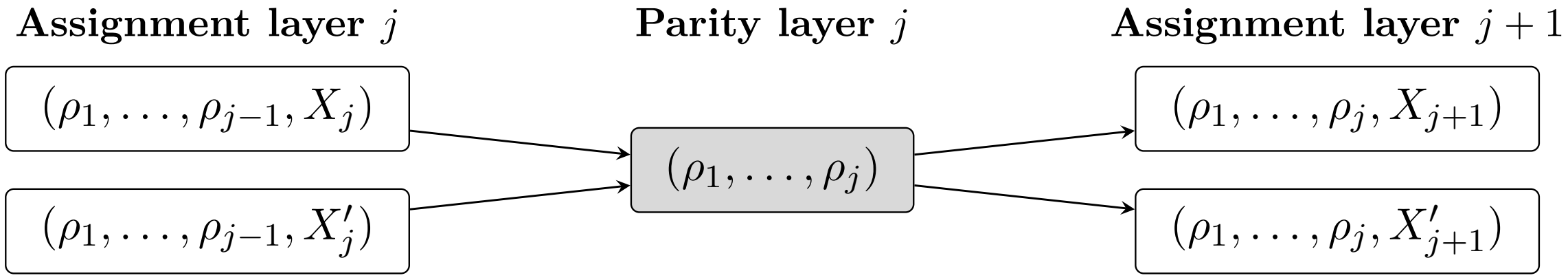

Figure~\ref{fig:dst-transition} shows the transition
between two consecutive assignment layers. At each
step $j<d$, a path replaces its current assignment
$X_j$ by one of its parity labels $\rho_j$ and keeps
all earlier labels. It can then choose any assignment
to the next set.

Thus each vertex in the last assignment layer records
one parity label for each of the first $d-1$ sets
and an assignment to the last set.

We fix in advance the number of clause lists and the
number of terminals per list. This lets us specify
every vertex and every edge cost before inspecting
a single clause. \emph{For fixed parameters, only the
edges from the last assignment layer to the terminals
depend on $\varphi$.}

\section{The Directed Steiner Tree Construction}
\label{sec:construction}

Let $\varphi$ be a $3$-CNF formula with $m$ clauses.
After discarding unused variables, at most $3m$
variables remain. We specify the parameters of
the construction in the analysis.

Recall that, for fixed parameters, only the edges
from the last assignment layer to the terminals
depend on the clauses of $\varphi$.

\subsection{Notation}

Partition the variables into $d$ sets
$V_1,\ldots,V_d$ whose sizes differ by at most one.
Arrange each set in a cube of side length
\(
    a=\left\lceil(3m/d)^{1/3}\right\rceil,
\)
filling the remaining positions with dummy variables.
We identify each variable with its position in the
cube. An assignment $X$ to a set specifies a bit
$X(x)$ at every position $x$ of its cube.

The $3a$ \emph{coordinate planes} of the cube are
the $a\times a$ slices obtained by fixing one of
the three coordinates.

Each position $x$ belongs to exactly three planes,
one in each direction. We denote the set of these
three planes by $\mathcal P(x)$.

We use two additional positive integer parameters
$R$ and $\ell$, whose values we specify in the
analysis. We will only consider clause lists in
which the variables of each set occur at most
$R$ times in total.

A \emph{parity label} $\rho$ and a \emph{query table}
$\tau$ are both tables with $R$ rows and $\ell$
columns. When determining the edges into a terminal,
we use a separate row for each variable occurrence
from the corresponding set and compare $\ell$ pairs
of entries for each occurrence.

Each entry of either table specifies a subset of
the $3a$ coordinate planes. We refer to the planes
in this subset as the \emph{selected planes}.

In addition, each entry of a parity label contains
one bit for each of the $3a$ planes, whether selected
or not, while each entry of a query table contains
a single bit.

\begin{definition}[Parity labels of an assignment]
    For an assignment $X$, let $\mathcal R(X)$ denote
    the set of parity labels satisfying the following
    rule in every entry.

    The bit corresponding to a plane $H$ is the XOR
    of $X(x)$ over all positions $x\in H$ for which
    the other two planes through $x$ are selected.
    An empty XOR is zero.
\end{definition}

For a fixed assignment $X$, each entry admits
$2^{3a}$ choices of selected planes, and each
choice uniquely determines all its parity bits.
Thus every assignment has exactly
\[
    Q:=|\mathcal R(X)|=2^{3aR\ell}
\]
parity labels.

\subsection{The formula-independent part of the graph}
\label{sec:fixed-graph}

\paragraph{Vertices.}
The graph consists of $2d+1$ layers. We create
one vertex for every tuple in the following table,
where each $\rho_j$ ranges over all parity labels,
each $\tau_j$ over all query tables, and $X$ over
all assignments to $V_j$.

\begin{center}
\renewcommand{\arraystretch}{1.3}
\begin{tabular}{@{}lll@{}}
\hline
\textbf{Layer} & \textbf{Vertex} & \textbf{Range} \\
\hline
Root
    & $r$
    & \\
Assignment layer $j$
    & $(\rho_1,\ldots,\rho_{j-1},X)$
    & $1\leq j\leq d$ \\
Parity layer $j$
    & $(\rho_1,\ldots,\rho_j)$
    & $1\leq j<d$ \\
Terminals
    & $(i,\tau_1,\ldots,\tau_{d-1})$
    & $1\leq i\leq\lceil m^t/2\rceil$ \\
\hline
\end{tabular}
\end{center}

We identify the root with the empty tuple.

\paragraph{Edges.}
For each vertex in assignment layer $j$, add the
incoming edge shown below. If $j<d$, also add the
outgoing edge for every $\rho\in\mathcal R(X)$.
The numbers above the edges indicate their costs.

\[
    (\rho_1,\ldots,\rho_{j-1})
    \xrightarrow{\quad Q^{1-j}\quad}
    (\rho_1,\ldots,\rho_{j-1},X)
    \xrightarrow{\quad 0\quad}
    (\rho_1,\ldots,\rho_{j-1},\rho).
\]

In particular, the root has an edge of cost one
to every assignment to $V_1$.

\begin{figure}[htb]
\centering
\resizebox{\linewidth}{!}{%
\begin{tikzpicture}[
    >=stealth,
    head/.style={font=\small\bfseries},
    layer/.style={anchor=west,font=\small},
    vertex/.style={draw=black!75,rounded corners=2pt,
        minimum height=6.7mm,inner xsep=5pt,fill=white},
    assignment/.style={vertex,minimum width=16mm},
    parity/.style={vertex,fill=black!6,minimum width=12mm},
    arc/.style={->,semithick,draw=black!85}]
    \colorlet{first}{blue!50!black}
    \colorlet{second}{orange!65!black}

    \node[head,anchor=west] at (-7.8,.85) {Layer};
    \node[head] at (0,.85) {Vertices};
    \node[head] at (5.45,.85) {Cost to enter};
    \draw[black!55] (-7.8,.47) -- (6.72,.47);
    \foreach \y/\name in {0/Root,-1.24/Assignment 1,
        -2.53/Parity 1,-3.93/Assignment 2,
        -5.33/Parity 2,-6.57/Assignment 3}
        \node[layer] at (-7.8,\y) {\name};
    \foreach \y/\price in {-1.24/1,-2.53/0,-3.93/{1/Q},
        -5.33/0,-6.57/{1/Q^2}}
        \node at (5.45,\y) {$\price$};

    \node[draw,circle,minimum size=6.5mm] (r) at (0,0) {$r$};
    \node[assignment] (x) at (0,-1.24) {$X_1$};
    \draw[arc] (r) -- (x);

    \foreach \offset/\labelone/\ink in
        {-2.32/{\rho_1}/first,2.32/{\rho'_1}/second}{
        \begin{scope}[xshift=\offset cm]
            \def\prefix{\textcolor{\ink}{\labelone}}
            \node[parity] (p) at (0,-2.53) {$\prefix$};
            \node[assignment] (y) at (-1.07,-3.93) {$(\prefix,X_2)$};
            \node[assignment] (yy) at (1.07,-3.93) {$(\prefix,X'_2)$};
            \node[parity] (q) at (0,-5.33) {$(\prefix,\rho_2)$};
            \node[assignment] (z) at (0,-6.57) {$(\prefix,\rho_2,X_3)$};
            \foreach \u/\v in {x/p,p/y,p/yy,y/q,yy/q,q/z}
                \draw[arc] (\u) -- (\v);
        \end{scope}
    }
\end{tikzpicture}%
}
\caption{Selected paths for $d=3$. Within each branch, the paths
through $X_2$ and $X'_2$ merge at the second parity layer.
The vertices $(\rho_1,\rho_2)$ and $(\rho'_1,\rho_2)$ remain
distinct because they retain different first labels.
The right column gives the cost of each edge entering the layer.}
\label{fig:dst-layers}
\end{figure}
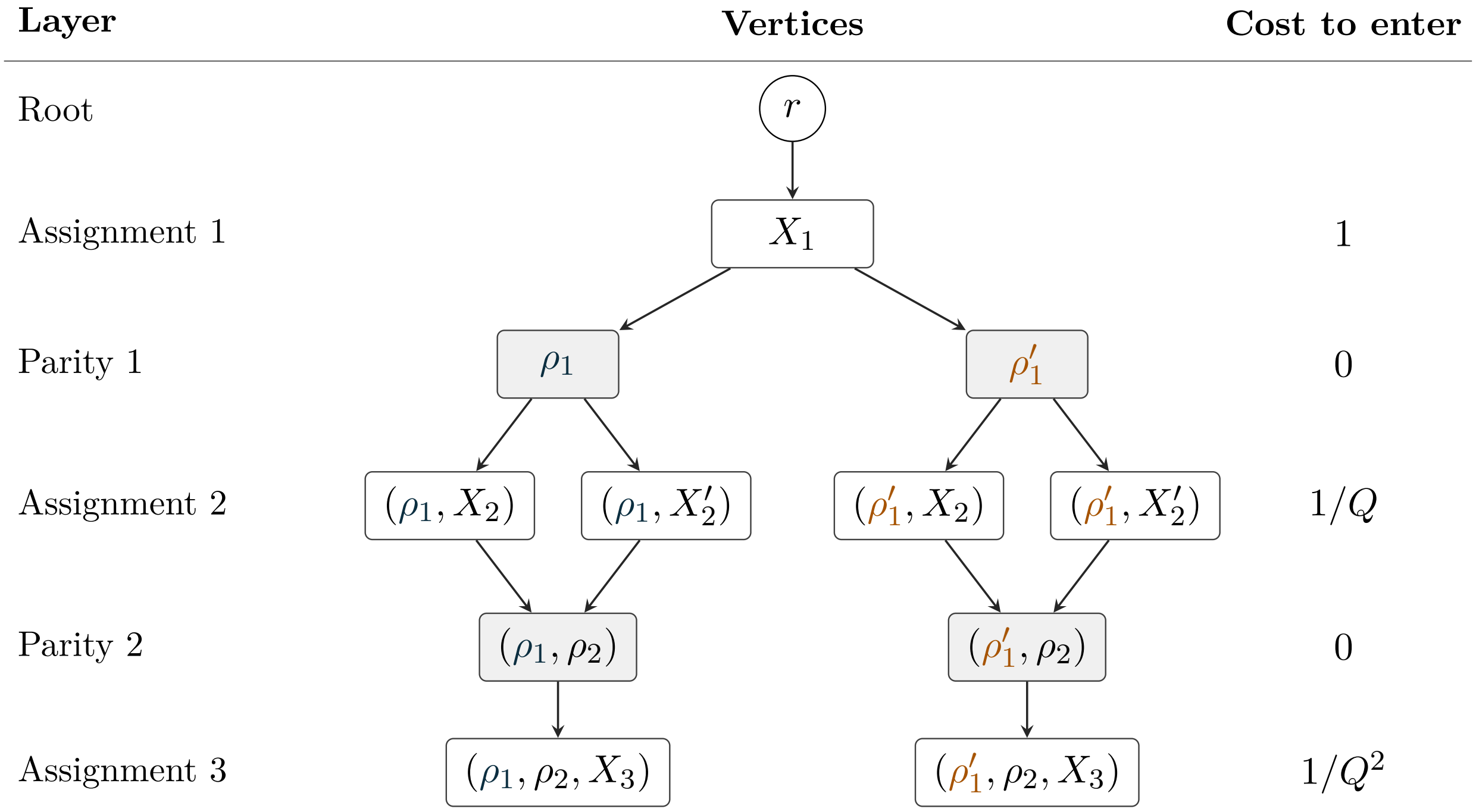

In Figure~\ref{fig:dst-layers}, the first assignment
$X_1$ admits the distinct labels $\rho_1$ and
$\rho'_1$, while the assignments $X_2$ and $X'_2$
share a label $\rho_2$.

\paragraph{Private edges.}
Each entry of a query table contains $3a$ bits
specifying the selected planes and one additional
bit. Since a table has $R\ell$ entries, there are
$2^{(3a+1)R\ell}$ possible query tables.

For each of the $\lceil m^t/2\rceil$ list indices,
we create one terminal for every choice of $d-1$
query tables. Hence the total number of terminals $K$ is
\[
    K=\left\lceil\frac{m^t}{2}\right\rceil
      \left(2^{(3a+1)R\ell}\right)^{d-1}
     =\left\lceil\frac{m^t}{2}\right\rceil
      2^{(3a+1)(d-1)R\ell}.
\]
Let $F>0$ be a parameter that we will choose
in \cref{sec:dst-soundness}.
We add a \emph{private edge}\footnotemark{} of cost
$F/K$ from the root to each terminal.
These edges guarantee a feasible solution of cost
$F$ even if some terminals are unreachable through
the assignment layers.

\footnotetext{Private edges are the only edges that
skip layers. To keep the graph layered, we may
replace each such edge by a path with a
vertex in each intermediate layer, assigning cost
$F/K$ to its first edge and zero to all remaining
edges.}

\subsection{Edges from the last assignment layer to the terminals}
\label{sec:terminal-edges}

Only the edges from the last assignment layer to the
terminals depend on the clauses of $\varphi$.

Consider all ordered lists of $t$ clauses of $\varphi$,
allowing repetitions. We say that a list is
\emph{eligible} if, for each $j$, the variables
from $V_j$ occur at most $R$ times in total.
We retain the first $\lceil m^t/2\rceil$ eligible
lists in lexicographic order of clause indices and
number them accordingly.

Fix a terminal $(i,\tau_1,\ldots,\tau_{d-1})$ and
consider the $i$-th retained list. For each $j<d$,
order the occurrences of variables from $V_j$
according to their order of appearance in the list,
reading each clause from left to right. Assign the
$k$-th such occurrence to row~$k$ of $\tau_j$.
Since the list is eligible, each table has enough
rows.

Now consider a vertex $(\rho_1,\ldots,\rho_{d-1},X)$
in the last assignment layer. For each $j<d$, we
pair the rows of $\rho_j$ and $\tau_j$ by row
number, as illustrated in
Figure~\ref{fig:dst-terminal-edges}.

Each pair of rows is associated with the position
of its variable in the cube. We associate the
remaining rows, which we call \emph{padding rows},
with position $(1,1,1)$.

We next define the set of values \emph{permitted}
by a pair of rows at a position $x$.
Let $\mathcal P(x)$ denote the three planes
passing through $x$.

Consider two corresponding entries of the rows.
Each entry specifies a selection of planes.
The entry of $\rho_j$ additionally specifies a
parity bit for each plane, while the entry of
$\tau_j$ specifies a single query bit.
We compare the query bit with the XOR of the
three parity bits corresponding to the planes
in $\mathcal P(x)$.

The values permitted by the two entries depend
on their selections of planes and on whether
these two bits agree, according to the table
in Figure~\ref{fig:dst-terminal-edges}.

\ifdefined\thefigure\else
  \documentclass[11pt]{article}
  \usepackage[paperwidth=174mm,paperheight=65mm,margin=7mm]{geometry}
  \usepackage{graphicx,tikz}
  \pagestyle{empty}
  \setcounter{section}{2}
  \setcounter{subsection}{2}
  \setcounter{figure}{4}
  \def\DSTfinishTerminalSection{\end{document}}
  \begin{document}
\fi

\begin{figure*}[htbp]
\centering
\begingroup
\def\dstRowFont{\fontsize{10.95}{13}\selectfont}
\def\dstRowSmall{\fontsize{10}{12}\selectfont}
\dstRowFont
\resizebox{\linewidth}{!}{%
\begin{tikzpicture}[
    x=1cm,y=-1cm,>=stealth,
    every node/.style={inner sep=0pt},
    rule/.style={draw=black!52,line width=.36pt},
    hdr/.style={font=\dstRowSmall\bfseries}]
  \definecolor{dstRowInk}{RGB}{0,101,96}
  \foreach \x/\name in {1.22/{\rho_j},4.39/{\tau_j}}{
    \begin{scope}[xshift=\x cm]
      \node at (1.27,.02) {$\name$};
      \fill[dstRowInk!14] (0,1.43) rectangle (2.54,2.05);
      \fill[dstRowInk] (1.00,1.43) rectangle (1.54,2.05);
      \draw[rule] (0,.46) rectangle (2.54,3.02);
      \foreach \v in {.48,1.00,1.54,2.06}
        \draw[black!30,line width=.3pt] (\v,.46)--(\v,3.02);
      \foreach \w in {1.43,2.05}
        \draw[dstRowInk,line width=.52pt] (0,\w)--(2.54,\w);
      \foreach \v in {.24,1.27,2.30}
        \foreach \w in {.935,2.535}
           \node[font=\dstRowSmall] at (\v,\w) {$\vcenter{\hbox{$\vdots$}}$};
      \foreach \v in {.74,1.80}
          \node at (\v,1.74) {$\vcenter{\hbox{$\cdots$}}$};
    \end{scope}
  }
  \node[anchor=west] at (0,1.74) {Row $k$};
  \draw[densely dashed,draw=dstRowInk] (3.76,1.74)--(4.39,1.74);
  \draw[line width=.65pt] (7.55,-.28)--(16.50,-.28);
  \node[hdr,anchor=west] at (7.62,.12) {Plane selections};
  \node[hdr] at (12.86,.12) {Bits agree};
  \node[hdr] at (15.31,.12) {Bits differ};
  \draw[rule] (7.55,.53)--(16.50,.53);
  \node[anchor=west] at (7.62,.96) {Differ exactly on $\mathcal P(x)$};
  \node[anchor=west] at (7.62,1.79) {Identical};
  \node[anchor=west] at (7.62,2.62) {Otherwise};
  \node at (12.86,.96) {$\{0\}$};
  \node at (15.31,.96) {$\{1\}$};
  \node at (12.86,1.79) {$\emptyset$};
  \node at (15.31,1.79) {$\{0,1\}$};
  \node at (12.86,2.62) {$\emptyset$};
  \node at (15.31,2.62) {$\emptyset$};
  \draw[line width=.65pt] (7.55,3.02)--(16.50,3.02);
\end{tikzpicture}%
}\par
\endgroup
\caption{The shaded rows correspond to the $k$-th occurrence
of a variable from $V_j$. The table gives the values permitted
by the two dark entries at the position $x$ of that variable.}
\label{fig:dst-terminal-edges}
\end{figure*}

\ifdefined\DSTfinishTerminalSection\expandafter\DSTfinishTerminalSection\fi

The set of values permitted by a pair of rows
is the intersection of the sets permitted by
their $\ell$ pairs of corresponding entries.

Each occurrence of a variable from the first
$d-1$ sets permits the values given by its
associated pair of rows. In particular, repeated
occurrences of the same variable use distinct
rows and need not permit a common value.
Each occurrence of a variable $x\in V_d$
permits only $X(x)$.

We add a zero-cost edge
\[
    (\rho_1,\ldots,\rho_{d-1},X)
    \longrightarrow
    (i,\tau_1,\ldots,\tau_{d-1})
\]
if and only if both of the following conditions hold.
\begin{enumerate}
    \item Every pair of corresponding rows,
    including padding rows, permits at least
    one value.

    \item Every clause in the list contains
    a positive literal permitting~$1$ or a
    negative literal permitting~$0$.
\end{enumerate}

Figure~\ref{fig:dst-full} illustrates the full
construction. In particular, copies of the same
assignment to $V_d$ may have different outgoing
edges, depending on their preceding parity labels.

\ifdefined\thefigure\else
  \documentclass[11pt]{article}
  \usepackage[paperwidth=170mm,paperheight=124mm,margin=6mm]{geometry}
  \usepackage{graphicx,tikz}
  \pagestyle{empty}
  \def\DSTfinishSchematic{\end{document}}
  \begin{document}
\fi
\begin{figure*}[htbp]
\centering
\begingroup
\def\DSTmain{\fontsize{10.95}{13.6}\selectfont}
\def\DSTsmall{\fontsize{10}{12}\selectfont}
\def\DSTrowunit{7.75mm}
\ifdefined\DSTfinishSchematic\else
  \ifdim\textheight<235mm
    \def\DSTrowunit{7.2mm}
  \fi
\fi
\DSTmain
\resizebox{\linewidth}{!}{%
\begin{tikzpicture}[
    x=1cm,y=-\DSTrowunit,>=stealth,
    layer/.style={anchor=west,font=\DSTsmall\bfseries},
    price/.style={anchor=west,font=\DSTsmall\itshape,text=black!70},
    vertex/.style={draw,rounded corners=2pt,minimum width=11mm,
        minimum height=6.1mm,inner xsep=4pt,inner ysep=2pt},
    copy/.style={vertex,draw=black!80,fill=black!10},
    fixed/.style={->,semithick,draw=black!85},
    final/.style={->,line width=.80pt,draw=teal!76!black},
    terminal/.style={draw,circle,inner sep=0pt,minimum size=2.4mm}]

    \node[layer] at (-10.15,0)    {Root};
    \node[price] at (-10.15,.82)  {Cost $1$};
    \node[layer] at (-10.15,1.65) {Assignments to $V_1$};
    \node[price] at (-10.15,2.48) {Cost $0$};
    \node[layer] at (-10.15,3.3)  {Parity labels};
    \node[price] at (-10.15,4.12) {Cost $1/Q$};
    \node[layer] at (-10.15,4.95) {Assignments to $V_2$};
    \node at (-8.66,5.94)         {$\vdots$};
    \node[layer] at (-10.15,7.04) {Parity labels};
    \node[price] at (-10.15,7.86) {Cost $1/Q^{d-1}$};
    \node[layer] at (-10.15,8.69) {Assignments to $V_d$};
    \node[price] at (-10.15,9.84) {Cost $0$};
    \node[layer] at (-10.15,11)   {Terminals};

    \node[draw,circle,minimum size=6mm] (r) at (0,0) {$r$};
    \node[vertex] (xx) at (-4.30,1.65) {$X'_1$};
    \node[copy] (x) at (0,1.65) {$X_1$};
    \node[vertex] (xxx) at (4.30,1.65) {$X''_1$};
    \node[vertex] (a) at (-4.3,3.3) {$\rho'_1$};
    \node[vertex] (b) at (0,3.3) {$\rho_1$};
    \node[vertex] (c) at (4.3,3.3) {$\rho''_1$};
    \foreach \x in {-2.15,2.15}{
        \node at (\x,1.65) {$\cdots$};
        \node at (\x,3.3) {$\cdots$};
    }
    \foreach \u/\v in {r/x,r/xx,r/xxx,x/a,x/b,x/c,xx/a,xxx/c}
        \draw[fixed] (\u) -- (\v);

    \foreach \branch/\xoffset/\firstlabel/\lastlabel in {
         a/-4.3/{\rho'_1}/{\rho'_{d-1}},
         b/0/{\rho_1}/{\rho_{d-1}},
         c/4.3/{\rho''_1}/{\rho''_{d-1}}}{
        \begin{scope}[xshift=\xoffset cm]
          \node[copy] (y) at (-.96,4.95) {$(\firstlabel,X_2)$};
          \node[vertex] (yy) at (.96,4.95) {$(\firstlabel,X'_2)$};
          \draw[fixed] (\branch) -- (y);
          \draw[fixed] (\branch) -- (yy);
          \node at (0,5.94) {$\vdots$};
          \node[vertex] (p) at (0,7.04) {$(\firstlabel,\ldots,\lastlabel)$};
          \node[copy] (z\branch) at (0,8.69) {$(\firstlabel,\ldots,\lastlabel,X_d)$};
          \draw[fixed] (p) -- (z\branch);
        \end{scope}
    }

    \foreach \branch/\xoffset/\idx in {l/-3.28/i,r/3.28/{i'}}{
       \begin{scope}[xshift=\xoffset cm]
         \foreach \j in {1,...,9}
             \node[terminal] (\branch\j) at ({(\j-5)*.66},11) {};
         \draw[thin,black!75] (-2.76,11.3) -- (-2.76,11.43)
            -- (2.76,11.43) -- (2.76,11.3);
         \node[font=\DSTsmall] at (0,11.8) {Copies of list $\idx$};
       \end{scope}
    }
    \node at (0,11) {$\cdots$};
    \foreach \i in {1,...,6} \draw[final] (za) -- (l\i);
    \foreach \i in {6,...,9} \draw[final] (zb) -- (l\i);
    \foreach \i in {1,...,4} \draw[final] (zb) -- (r\i);
    \foreach \i in {4,...,9} \draw[final] (zc) -- (r\i);

    \draw[->,semithick,dashed,rounded corners=5pt,draw=black!65]
       (r.east) -- (6.77,0) -- (6.77,11) -- (r9.east);
    \node[font=\DSTsmall\itshape,text=black!70,fill=white,
          inner xsep=5pt] at (3.65,0) {Private edge of cost $F/K$};
\end{tikzpicture}%
}
\par
\endgroup
\def\DSTschematicCaption{%
The shaded vertices correspond to one assignment $X_1,\ldots,X_d$.
Terminals within each bracket differ only in their query tables.
\emph{Only the teal edges from the last assignment layer to the terminals
depend on $\varphi$.} The dashed edge is one of the $K$ private edges.}
\ifdefined\DSTfinishSchematic
  \par\smallskip
  \parbox{\linewidth}{\normalsize\DSTschematicCaption}
\else
  \setlength{\abovecaptionskip}{6pt}
  \caption{\DSTschematicCaption}
  \label{fig:dst-full}
\fi
\end{figure*}
\ifdefined\DSTfinishSchematic\expandafter\DSTfinishSchematic\fi

This completes the construction.

\section{Analysis of the Directed Steiner Tree Reduction}
\label{sec:dst-analysis}

Recall that $K$ denotes the number
of terminals, and $F$ is a value of a feasible solution given \emph{private} edges. For the proof, we will establish the
following two properties.

\begin{itemize}
    \item \textbf{Completeness.}
    If $\varphi$ is satisfiable, there exists a
    solution of cost at most $d$ reaching all
    $K$ terminals.

    \item \textbf{Soundness.}
    If every assignment violates at least a
    $\delta$ fraction of the clauses of $\varphi$,
    every subgraph reaching $z$ distinct terminals
    from the root has cost at least $Fz/K$.
\end{itemize}

We assume throughout that $m$ is sufficiently large and that each variable
occurs in at most $\Delta$ clauses. 
Recall that the PCP theorem of \cite{Din07} maps every unsatisfiable
$3$-CNF formula to a formula in which every
assignment violates at least a $\delta$ fraction
of the clauses, for some absolute constant
$\delta>0$. Fix an integer $g\geq 2$ such that
$1/g\leq\delta$. Let
$J=\lceil\log_2(2m)\rceil$. For all integers
$2\leq d\leq m$ and $J\leq t\leq m$, set
\[
    R=1000(1+\Delta)(\lfloor t/d\rfloor+J),\qquad
    \ell=10000g\min\{t,dJ\},\qquad F=2^{\lfloor t/(8g)\rfloor}.
\]
We take $m$ sufficiently large that $J\geq16g$ and
$\log_2(1+R)\leq3J$. These bounds hold uniformly in $d,t$
since $g,\Delta$ are fixed and $R=O(m)$.

We first verify that the construction can retain
$\lceil m^t/2\rceil$ clause lists.

\begin{claim}[Retained clause lists]
    \label{cl:retained-lists}
    At least half of the $m^t$ ordered clause lists contain at most
    $R$ variable occurrences from each $V_j$.
\end{claim}

\begin{proof}
    Sample $t$ clauses independently and uniformly. Fix $V_j$ and
    let $Y$ count the positions whose clause contains a variable
    from $V_j$. Since $V_j$ has at most $\lceil 3m/d\rceil$
    non-dummy variables, each position contributes with probability
    at most $\Delta\lceil 3m/d\rceil/m\leq4\Delta/d$. Hence
    \[
        \mathbb E[2^Y]\leq(1+4\Delta/d)^t\leq 2^{6\Delta t/d}.
    \]
    Each position contributes at most three occurrences. By Markov's
    inequality, the probability of more than $R$ occurrences from
    $V_j$ is at most
    \[
        \Pr[Y>R/3]\leq 2^{6\Delta t/d-R/3}\leq 2^{-J},
    \]
    since $\lfloor t/d\rfloor+J\geq\max\{t/d,J\}$.
    A union bound over the $d$ sets gives $d\,2^{-J}\leq1/2$.
\end{proof}

\begin{claim}[Size of the construction]
    \label{cl:construction-size}
    The graph is acyclic. Both the encoding length
    of the instance and its construction time are
    at most
    \[
        2^{O(a^3+t\log m+daR\ell)}.
    \]
\end{claim}

\begin{proof}
    The graph is acyclic since every edge goes
    from an earlier layer to a later one.

    Consider the number of bits needed to describe
    a vertex. An assignment requires $a^3$ bits,
    while a clause list can be specified using
    $O(t\log m)$ bits. Each parity label or query
    table consists of $R\ell$ entries of $O(a)$
    bits each.

    Since a vertex contains at most one assignment,
    one clause list index and at most $d-1$ tables,
    its description, including its layer, requires
    \[
        O(a^3+t\log m+daR\ell)
    \]
    bits. Thus even the number of ordered pairs of
    vertices is within the stated bound.

    We can enumerate all $m^t$ ordered clause lists and check eligibility
in polynomial time per list by counting the literal occurrences from
each set $V_j$ and verifying that each count is at most $R$.
    Given the selected lists, we can
    determine whether to add an edge between any
    two vertices in polynomial time in $m$.
    Moreover, all edge costs are rational numbers
    with polynomially many bits in their numerators
    and denominators.

    Hence both constructing and encoding the graph
    take time within the stated bound.
\end{proof}

\subsection{Parity labels and completeness}
\label{sec:dst-completeness}

Fix $j<d$ and an assignment $X$ to $V_j$. For a
position $x$, write $b_X(S)$ for the XOR of the
three parity bits on the planes through $x$ when
the selected set of planes is $S$.

\begin{claim}[The cubic XOR identity]
    \label{cl:xor-identity}
    For every position $x$ and every set $S$ of
    planes,
    \[
        b_X(S)\oplus b_X(S\triangle\mathcal P(x))
        =X(x).
    \]
\end{claim}

\begin{proof}
    Flip the selection of the three planes through $x$.
    If $y$ shares just one plane with $x$, its
    contribution is unchanged since neither of its
    other planes is flipped. If $y$ shares two,
    it contributes only if its third plane is
    selected. Then each shared plane contributes
    $X(y)$ exactly once, when the other shared
    plane is selected.

    Thus all terms away from $x$ cancel. Exactly
    one selection contains a majority of the three
    planes through $x$. The bit $X(x)$ occurs once
    or three times in that XOR and never in the other.
\end{proof}

Fix an assignment $X$ to $V_j$, where $j<d$, and
a retained list of clauses. Recall that each
occurrence of a variable in $V_j$ is associated
with a separate row of the parity label and the
query table. Each padding row is associated with
a fixed position in the cube.

For a row associated with a position $x$, we call
$X(x)$ the \emph{correct value} of that row.
This definition applies to padding rows as well,
even though they do not correspond to any variable
occurrence in the list.

To prove completeness, we need to reach every
copy of the terminal corresponding to this list.
Each such copy specifies a query table for $V_j$.
We therefore fix an arbitrary query table and
ask which parity labels of $X$ permit the correct
value in every row.

\begin{lemma}[Properties of parity labels]
    \label{lem:parity-properties}\mbox{}
    \begin{enumerate}
        \item For each $\tau_j$, exactly one label
        in $\mathcal R(X)$ permits the correct
        value in every row.

        \item Fix $\rho\in\mathcal R(X)$ and
        prescribe one bit per row. For a uniformly
        random $\tau_j$, the probability that $\rho$
        permits the prescribed bit in every row
        is $1/Q$.
    \end{enumerate}
\end{lemma}

\begin{proof}
    Consider one cell in a row associated with $x$.
    For fixed $X$, the selected planes determine
    the label entry.

    For part~(1), fix a query $(T,\beta)$. Only
    the selections $T$ and $T\triangle\mathcal P(x)$
    can permit a bit. The first permits both bits
    if $\beta\ne b_X(T)$ and neither otherwise.
    By Claim~\ref{cl:xor-identity}, the only bit
    permitted by the second is
    \[
        b_X(T\triangle\mathcal P(x))\oplus\beta
        =X(x)\oplus b_X(T)\oplus\beta.
    \]
    This equals $X(x)$ exactly when $\beta=b_X(T)$.
    Thus each cell has a unique choice permitting
    $X(x)$, and all cells together determine the
    unique label.

    For part~(2), fix the label entry with selection
    $S$ and let $v$ be the prescribed bit.
    Exactly two queries permit $v$. The query
    $(S,1-b_X(S))$ permits both bits, while
    $(S\triangle\mathcal P(x),b_X(S)\oplus v)$
    permits only $v$. Since all $R\ell$ queries
    are independent, the probability is
    \[
        \left(\frac{2}{2^{3a+1}}\right)^{R\ell}
        =2^{-3aR\ell}=\frac1Q.
        \qedhere
    \]
\end{proof}

We now use part~(1) of
\cref{lem:parity-properties} to establish
completeness. Fix a satisfying assignment of
$\varphi$. For each terminal, the lemma allows
us to select, at every stage before the last,
a parity label that permits all the correct
values. This gives a path from the root to
the terminal.

Although the assignment is fixed, the parity
labels along these paths may differ from one
terminal to another. We show that including
all these paths in a single solution costs
only one per stage.

\begin{lemma}[Completeness]
    \label{lem:completeness}
    If $\varphi$ is satisfiable, a subgraph of cost
    at most $d$ reaches all $K$ terminals from the root.
\end{lemma}

\begin{proof}
    Fix a satisfying assignment $(X_1,\ldots,X_d)$,
    extended arbitrarily to the dummy variables.
    For $j=1,\ldots,d$, include all edges entering
    or leaving each vertex of the form
    \[
        (\rho_1,\ldots,\rho_{j-1},X_j),
        \qquad
        \rho_i\in\mathcal R(X_i)
        \quad\text{for all }i<j.
    \]
    All these vertices are reachable by construction.
    At stage $j$ we pay for $Q^{j-1}$ edges of cost
    $Q^{1-j}$ each, so the total cost is $d$.

    Fix a terminal $(i,\tau_1,\ldots,\tau_{d-1})$.
    For each $j<d$, part~(1) of
    Lemma~\ref{lem:parity-properties} gives a label
    $\rho_j\in\mathcal R(X_j)$ permitting the
    correct values for $\tau_j$ on list $i$.
    Our subgraph reaches
    $(\rho_1,\ldots,\rho_{d-1},X_d)$.
    Every row permits a bit, and each listed clause
    has a literal whose satisfying value is permitted.
    Hence the subgraph contains the edge to the terminal.
\end{proof}

\subsection{Soundness}
\label{sec:dst-soundness}

Suppose that every assignment violates at least
a $\delta$ fraction of the clauses of $\varphi$.
Set
\[
    F=2^{\lfloor t/(8g)\rfloor}.
\]

Fix a subgraph $H$ reaching $z$ distinct terminals.
By deleting unreachable vertices and keeping one
incoming edge at every vertex except the root, we
may assume that $H$ is an arborescence.

We will charge each reached terminal to a single
edge on its path, so that every edge $e$ of cost
$w(e)$ receives at most $w(e)K/F$ charges.

Consider a terminal reached through the assignment
layers. Each clause violated by the assignment
along its path requires at least one variable
occurrence to permit an incorrect value.

Fix a terminal, an index $1\leq j<d$ and an
assignment $X$ to $V_j$.
A row of $\tau_j$ associated with position $x$ is
\emph{exceptional} for $X$ if some label in
$\mathcal R(X)$ permits $1-X(x)$ in that row.
This definition includes padding rows.

By the argument in the proof of
Lemma~\ref{lem:parity-properties}, a row is
exceptional precisely when every query $(T,\beta)$
in the row satisfies $\beta\ne b_X(T)$.

We allow up to
\[
    u=\left\lfloor\frac{t}{1000gdJ}\right\rfloor
\]
exceptional rows in each query table.

\paragraph{The charging rule.}

Charge each terminal reached by a private edge
to that edge. For every other terminal, let
$X_1,\ldots,X_d$ be the assignments along its
path and proceed as follows.

\begin{enumerate}
    \item If some stage $j<d$ has more than $u$
    exceptional rows for $X_j$, charge the terminal
    to the edge entering the first such assignment
    layer $A_j$.

    \item Otherwise, charge the terminal to the
    edge entering $A_d$.
\end{enumerate}

In the first case, we will show that only a small
fraction of the copies of any fixed list can have
so many exceptional rows at a given stage.
In the second case, the assignment along the path
violates at most $(d-1)u$ clauses in the list.

We will use the following two bounds on $u$.
\begin{equation}
    \label{eq:exception-parameters}
    (1+R)^{du}\leq F
    \qquad\text{and}\qquad
    \ell(u+1)\geq 10t.
\end{equation}
Indeed, since $\log_2(1+R)\leq 3J$ and $t\geq16g$,
\[
    du\log_2(1+R)
    \leq \frac{3t}{1000g}
    \leq \left\lfloor\frac{t}{8g}\right\rfloor.
\]
The second bound follows from the definition of
$\ell$, since $\min\{t,dJ\}(u+1)\geq t/(1000g)$.

\begin{claim}[Preceding parity labels]
    \label{cl:preceding-labels}
    Fix an edge $e$ entering assignment layer $j$ and a retained
    list. At most an $Fw(e)$ fraction of the choices of
    $\tau_1,\ldots,\tau_{j-1}$ can be extended to a terminal
    charged to $e$.
\end{claim}

\begin{proof}
    The unique path to the head of $e$ fixes $X_i$ and $\rho_i$
    for every $i<j$. At each such stage, the edge to the terminal
    requires every row to permit a bit, and the charging rule
    allows at most $u$ exceptional rows.

    Choose one permitted bit per row at stage $i$. Only exceptional
    rows can disagree with $X_i$, so the number of possible vectors
    is at most $\sum_{s=0}^u\binom{R}{s}\leq(1+R)^u$. For each
    fixed vector, part~(2) of Lemma~\ref{lem:parity-properties}
    gives probability $1/Q$ that $\rho_i$ permits it for a uniform
    $\tau_i$.

    By a union bound at each stage and independence across
    stages, the fraction is at most
    \[
        \left(\frac{(1+R)^u}{Q}\right)^{j-1}
        \leq Q^{1-j}(1+R)^{du}
        \leq Fw(e),
    \]
    where we used~\eqref{eq:exception-parameters} and $w(e)=Q^{1-j}$.
\end{proof}

We next obtain a factor of $1/F^2$ from $\tau_j$ if $j<d$,
and from the clause list itself if $j=d$.

\begin{claim}[Many exceptional rows]
    \label{cl:many-exceptions}
    Fix a retained list and an assignment $X$ to $V_j$, where $j<d$.
    A uniform $\tau_j$ has more than $u$ exceptional rows for $X$
    with probability at most $1/F^2$.
\end{claim}

\begin{proof}
    Fix the sets of planes in all query entries. The query bits
    remain independent and uniform, so each row is exceptional
    with probability $2^{-\ell}$, independently of all other rows.
    This holds even for repeated occurrences.
    Since $\ell\geq10000gJ\geq2\log_2 R$, a union bound gives
    \[
        \Pr[\text{more than }u\text{ exceptional rows}]
        \leq \binom{R}{u+1}2^{-\ell(u+1)}
        \leq 2^{-\ell(u+1)/2}
        \leq 2^{-5t}\leq F^{-2}.
        \qedhere
    \]
\end{proof}

So far, we have bounded the fraction of copies
of a fixed list that can be charged to an edge.
For edges entering $A_d$, we can also bound the
fraction of lists that contribute to the charge.

Indeed, the unique path in $H$ from the root to
the head of such an edge fixes a full assignment.
By the charging rule, this assignment violates
at most $(d-1)u$ clauses in any list with a copy
charged to the edge. We show that only a small
fraction of the retained lists have this property.

\begin{claim}[Almost satisfied clause lists]
    \label{cl:almost-satisfied}
    Fix a full assignment. A uniform retained list contains at
    most $(d-1)u$ violated clauses, counting repetitions, with
    probability at most $1/F^2$.
\end{claim}

\begin{proof}
    Let $Y$ count the violated clauses in a uniform list among all
    $m^t$ lists. Each position is violated independently with probability
    at least $1/g$. By Markov's inequality and~\eqref{eq:exception-parameters},
    \[
        \Pr[Y\leq(d-1)u]\leq 2^{(d-1)u}\mathbb E[2^{-Y}]
        \leq F\left(1-\frac1{2g}\right)^t
        \leq F\,2^{-t/(2g)}\leq F^{-3}.
    \]
    Retaining at least half the lists increases this bound by at
    most a factor of two, and $2F^{-3}\leq F^{-2}$.
\end{proof}

We are now ready to bound the number of terminals
charged to each edge. For an edge entering $A_j$,
we combine the bound on the preceding parity labels
with one of two estimates, depending on $j$.
If $j<d$, we use Claim~\ref{cl:many-exceptions}
to bound the fraction of copies with too many
exceptional rows. If $j=d$, we use
Claim~\ref{cl:almost-satisfied} to bound the
fraction of almost satisfied lists.

\begin{claim}[Charges to an edge]
    \label{cl:edge-charge}
    Every positive-cost edge $e$ receives at most $w(e)K/F$ charges.
\end{claim}

\begin{proof}
    A private edge costs $F/K$ and receives at most one charge.
    Fix an edge $e$ entering assignment layer $j$ and choose a
    uniform terminal. Since each retained list has the same number
    of copies, this amounts to sampling the list and all query
    tables independently and uniformly.

    If $j<d$, fix the list. A charge requires more than $u$
    exceptional rows in $\tau_j$ for the assignment $X_j$ fixed
    by $e$. By Claim~\ref{cl:many-exceptions}, this holds for at
    most a $1/F^2$ fraction of the choices of $\tau_j$.

    If $j=d$, the path to $e$ fixes a full assignment.
    If a listed clause is violated, the edge to the terminal
    requires an occurrence in that clause to permit the incorrect
    bit. Since $X_d$ is read directly, this occurrence must use
    an exceptional row at a stage $i<d$. Distinct clause positions
    require distinct such rows, even for repeated clauses.
    The charging rule allows at most $u$ per stage, so at most
    $(d-1)u$ clauses are violated. By Claim~\ref{cl:almost-satisfied},
    at most a $1/F^2$ fraction of the retained lists qualify.

    In either case the necessary condition depends only on the list
    and, for $j<d$, on $\tau_j$. For every choice satisfying it,
    the preceding tables are still independent and uniform.
    Hence Claim~\ref{cl:preceding-labels} bounds the probability
    of a charge by $F^{-2}\cdot Fw(e)=w(e)/F$. Multiplying by
    $K$ gives the claim.
\end{proof}

Claim~\ref{cl:edge-charge} completes the analysis
of our charging rule. We can now establish the
main lemma of this subsection.

\begin{lemma}[Soundness]
    \label{lem:soundness}
    Suppose every assignment violates at least a $\delta$ fraction
    of the clauses. For all sufficiently large $m$, all
    $2\leq d\leq m$ and all $J\leq t\leq m$, every subgraph
    reaching $z$ distinct terminals has cost at least $Fz/K$.
\end{lemma}

\begin{proof}
    Each reached terminal is charged once. Hence
    \[
        z\leq\sum_{e\in E(H)}\frac{w(e)K}{F}
        =\frac KF\operatorname{cost}(H).
        \qedhere
    \]
\end{proof}

\subsection{The approximation gap and hardness under Almost-ETH}
\label{sec:dst-hardness}

We conclude the analysis of our reduction by
establishing the following hardness result for
Directed Steiner Tree.

\begin{theorem}
    \label{thm:dst-hardness}
    Assuming Almost-ETH, there exists a constant
    $c>0$ such that Directed Steiner Tree on
    acyclic digraphs admits no 
    polynomial-time approximation algorithm
    with approximation ratio
    \[
        2^{c\left(
            \frac{\log N}{\log\log N}
        \right)^{5/9}},
    \]
    where $N$ denotes the encoding size of
    the instance.
\end{theorem}

\begin{proof}
    By Lemma~\ref{lem:completeness}, if $\varphi$
    is satisfiable, then $\operatorname{OPT}\leq d$.
    On the other hand, if every assignment violates
    at least a $\delta$ fraction of the clauses,
    taking $z=K$ in Lemma~\ref{lem:soundness}
    gives $\operatorname{OPT}\geq F$.

    Since $d=\lceil m^{1/10}\rceil$ and
    $t=\lceil\sqrt m\rceil$, the resulting
    approximation gap is at least
    \[
        \frac{F}{d}
        =\frac{2^{\lfloor t/(8g)\rfloor}}{d}
        =2^{\Omega(\sqrt m)}.
    \]

    By Claim~\ref{cl:construction-size}, we have
    $\log N=O(m^{9/10}\log m)$. Moreover, since
    $N\geq K\geq m^t/2$, we have
    $\log\log N=\Theta(\log m)$. Consequently,
    \[
        \left(\frac{\log N}{\log\log N}\right)^{5/9}
        =O(\sqrt m).
    \]
    Thus, for a sufficiently small constant
    $c>0$, the approximation ratio in the theorem
    is strictly smaller than $F/d$.

    Suppose that such an approximation algorithm
    exists. Given a $3$-CNF formula on $n$ variables,
    wep apply the sparsification lemma~\cite[Lemma~11]{Man26} with
    $s=\lceil n^{1/37}\rceil$. This produces at most
    $2^{O(n^{36/37})}$ formulas, each containing
    $O(n^{40/37})$ clauses, up to polynomial factors
    in the input length.

    We apply the PCP theorem of \cite{Din07} to each resulting
    formula. Since the number of clauses increases
    by at most a polylogarithmic factor, each
    resulting instance of gap $3$-SAT has at most
    \[
        m=n^{40/37+o(1)}
    \]
    clauses.

    We apply our reduction and run the approximation
    algorithm on each resulting instance. The
    approximation gap established above allows us
    to distinguish the two cases by checking whether
    the returned solution has cost strictly less
    than $F$. Instances with a bounded number of
    clauses can be solved by exhaustive search.

    By Claim~\ref{cl:construction-size}, the total
    running time, up to polynomial factors in the
    input length, is at most
    \begin{align*}
        2^{O(n^{36/37})}
        \cdot 2^{O(m^{9/10}\log m)}
        &\leq
        2^{O(n^{36/37})}
        \cdot 2^{n^{36/37+o(1)}}\\
        &=2^{n^{36/37+o(1)}}.
    \end{align*}
    Since $36/37<1$, this contradicts Almost-ETH.
\end{proof}

In particular, Theorem~\ref{thm:dst-hardness}
rules out every polylogarithmic approximation
for Directed Steiner Tree, establishing the
first part of Theorem~\ref{thm:main}.
The stronger approximation guarantee will be
essential in transferring this hardness result
to the remaining two problems.
\section{From Directed Steiner Tree to Max-Min Degree Arborescence}
\label{sec:dst-to-mmda}

In this section we prove \cref{thm:dst-to-mmda}.
We state that our reduction applies to arbitrary instances of
Directed Steiner Tree.

\subsection{The layered MMDA instance}
\label{sec:mmda-construction}

Let $G=(V,E)$ be a directed graph with nonnegative
edge costs, root $r$, and $K\geq 2$ terminals.
Given an integer $h\geq 1$ and a budget $B\geq 0$,
we construct a single-source layered MMDA instance
of depth $h$.

In a layered graph, a \emph{$b$-tree} is a tree rooted at
the source in which every vertex before the last layer
has at least $b$ children. The largest such integer $b$
is the \emph{branching factor} of the tree. MMDA asks
for a tree of maximum branching factor.

A $b$-tree of depth $h$ has at least $b^h$ leaves. We
therefore set
\[
    q=\left\lceil K^{1/h}\right\rceil,
\]
the smallest branching factor that guarantees at least
$K$ leaves. The layered graph will contain a $q$-tree
whenever $G$ admits a Steiner tree of cost at most $B$.

\paragraph{Vertices.}
Layer $0$ consists of a single copy of $r$. In layer $h$
we create $L=\lceil 2q^h/K\rceil$ copies of each terminal.
The total number of vertices in this layer satisfies
\begin{equation}\label{eq:mmda-leaves}
    2q^h\leq KL\leq 2q^h+K\leq 3q^h.
\end{equation}
In each intermediate layer we create $KL$ copies of
every vertex of $G$. This allows different branches
of a tree to use different copies of the same vertex.

\begin{figure}[htbp]
\centering
\resizebox{\linewidth}{!}{%
\begin{tikzpicture}[
  >=stealth, font=\small,
  group/.style={draw=black!70,rounded corners=2.5pt,fill=black!2,
     minimum width=2.04cm,minimum height=.65cm,inner sep=2pt},
  sink/.style={group,draw=teal!65!black,fill=teal!8},
  arc/.style={->,semithick,draw=black!70},
  layer/.style={font=\small\bfseries},
  bound/.style={font=\small, text=teal!50!black}]
  \foreach \x/\name in {0/0,3.0/1,6.85/2,10.8/{h-1},14.7/h}
     \node[layer] at (\x,2.12) {Layer $\name$};
  \node[draw,circle,minimum size=6.5mm] (r) at (0,0) {$r$};
  \foreach \x/\i in {3.0/a,6.85/b,10.8/c}{
    \foreach \y/\v in {1.27/u,0/v,-1.55/w}
        \node[group] (\i\v) at (\x,\y)
            {$\v\quad{\scriptstyle\bullet\;\cdots\;\bullet}$};
    \node at (\x,-.67) {$\vdots$};
  }
  \foreach \y/\id/\v in {1.27/1/1,0/2/2,-1.55/last/K}
    \node[sink] (t\id) at (14.7,\y)
        {$t_{\v}\quad{\scriptstyle\bullet\;\cdots\;\bullet}$};
  \node at (14.7,-.67) {$\vdots$};
  \draw[black!55] (1.98,-2.03) |- (6.9,-2.16) -| (11.82,-2.03);
  \node at (6.9,-2.52) {$KL$ copies of each original vertex};
  \draw[teal!65!black] (13.68,-2.03) |- (14.7,-2.16) -| (15.72,-2.03);
  \node[text=teal!50!black] at (14.7,-2.52) {$L$ copies per terminal};
  \foreach \u/\v in {r/au,r/av,r/aw,au/bu,av/bv,aw/bw,
                      au/bv,aw/bv,cu/t1,cv/t2,cw/tlast,cv/t1}
      \draw[arc] (\u) -- (\v);
  \foreach \y in {1.27,0,-1.55}
      \node at (8.825,\y) {$\cdots$};
  \node[bound] at (.91,1.23) {$D_0=8B$};
  \node[bound] at (4.925,1.57) {$D_1$};
  \node[bound] at (12.75,1.57) {$D_{h-1}$};
\end{tikzpicture}%
}
\caption{The layered graph for $K$ terminals. Each box
groups all copies of one vertex in a layer. An arrow joins
every copy in the first box to every copy in the second.
Only some edges are shown.}
\label{fig:mmda-layers}
\end{figure}
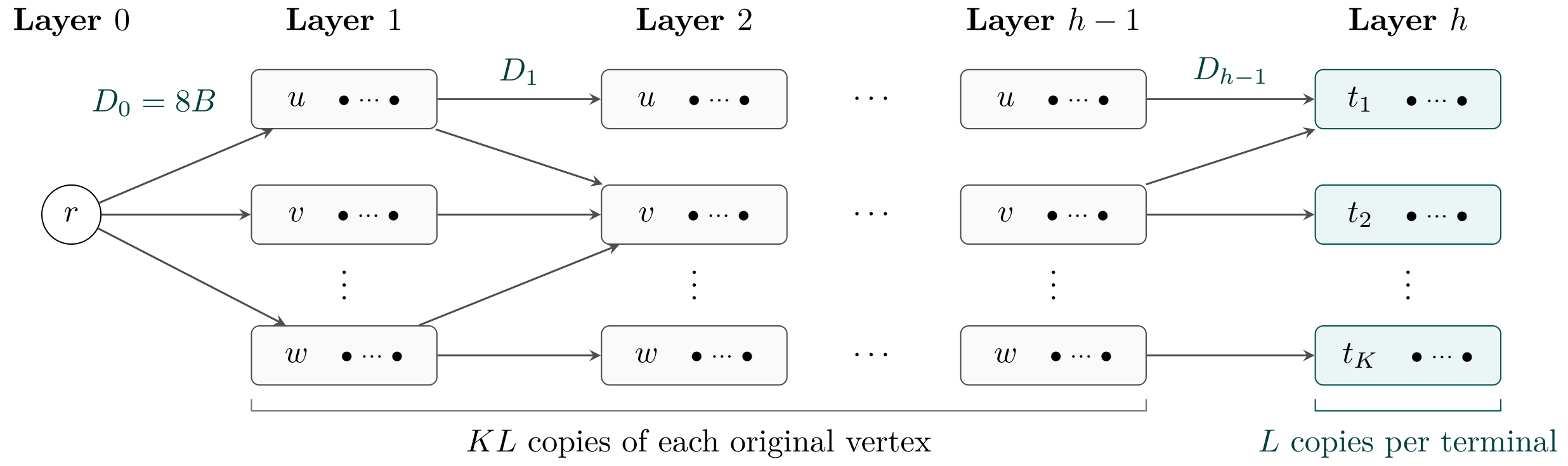

\paragraph{Edges.}
Let $\operatorname{dist}_G(u,v)$ denote the cost of a
shortest directed path from $u$ to $v$ in $G$, or
$\infty$ if no such path exists. For $0\leq i<h$, add
an edge from each copy of $u$ in layer $i$ to each copy
of $v$ in layer $i+1$ if and only if
\[
    \operatorname{dist}_G(u,v)\leq D_i,
    \qquad D_i=8B\left(\frac{3}{2q}\right)^i.
\]
In particular, copies of the same vertex in consecutive
layers are always joined by an edge, since
$\operatorname{dist}_G(u,u)=0$.
Figure~\ref{fig:mmda-layers} shows the resulting graph.

\subsection{The Directed Steiner Tree algorithm}
\label{sec:mmda-algorithm}

We build a subgraph of $G$ in a sequence of iterations,
starting with $r$ alone. We call the terminals that are
not yet reachable from $r$ in the current subgraph the
\emph{remaining terminals}. In each iteration, we add
a tree rooted at $r$ that reaches at least one remaining
terminal. We stop when all terminals are reachable
from $r$.

Our goal in each iteration is to find a tree of low cost
per newly reached terminal. For this purpose, we use a
$\rho$-approximation algorithm $\mathcal{A}$ for
single-source layered MMDA of depth $h$, where
$\rho\geq 2$. We fix the depth
$1\leq h\leq\lceil\log_2 K\rceil$ throughout the
algorithm.

Consider an iteration with $k\geq 2$ remaining terminals.
For each budget $B$, we construct an auxiliary layered
graph as in Section~\ref{sec:mmda-construction}, taking
the $k$ remaining terminals as the terminal set.
The original graph $G$ and its edge costs remain
unchanged throughout the algorithm.

In particular, in each iteration we set
\[
q=\left\lceil k^{1/h}\right\rceil
\qquad\text{and}\qquad
L=\left\lceil\frac{2q^h}{k}\right\rceil.
\]
The last layer contains $L$ copies of each remaining
terminal, while each intermediate layer contains $kL$
copies of every vertex of $G$, including terminals
already reached. The edges between successive layers
are determined by the distances in the original graph
$G$ and the thresholds
\[
D_i=8B\left(\frac{3}{2q}\right)^i,
\qquad 0\leq i<h.
\]
Thus, as the number of remaining terminals decreases,
both the number of copies of each vertex and the
distance thresholds may change.

If the last layer is reachable from $r$, we retain only
vertices lying on paths from $r$ to the last layer and
run $\mathcal{A}$ on the resulting graph. Let $b$ be
the branching factor of the returned tree.

We prune this tree by keeping exactly $b$ children of
each vertex before the last layer and discarding the
subtrees rooted at its other children. This is always
possible by the definition of the branching factor.
The resulting tree has exactly $b^h$ leaves, and every
edge from layer $i$ to layer $i+1$ has exactly
$b^{h-i-1}$ leaves below it. This will allow us to
divide the cost of each edge equally among the leaves
it serves.

We replace each edge of the pruned tree by a shortest
directed path in $G$. From the union of these paths,
we extract a tree rooted at $r$, which we call the
\emph{candidate tree for budget $B$}. As we show in
the next subsection, setting $B$ to the cost of an
optimal Steiner tree in the original instance yields
the desired bound on the cost per newly reached
terminal.

Although this cost is unknown, we can guarantee that
the corresponding layered graph is among those obtained
by considering the following set of at most $h|V|^2$
budgets.
\[
\mathcal{B}_k :=
\left\{
\frac{\operatorname{dist}_G(u,v)}{8}
\left(\frac{2q}{3}\right)^i
\;\middle|\;
u,v\in V,\;
0\leq i<h,\;
\operatorname{dist}_G(u,v)<\infty
\right\}.
\]
Indeed, for a fixed iteration, the budget determines
only which edges appear in the layered graph. By the
definition of the distance thresholds, $\mathcal{B}_k$
contains every budget at which an edge first appears,
as well as zero by taking $u=v$. Thus rounding any
budget down to the nearest element of $\mathcal{B}_k$
leaves the layered graph unchanged.

We now describe the formal algorithm. If any terminal
is unreachable from $r$ in $G$, report infeasibility
and stop. Otherwise, start with the subgraph consisting
of $r$ alone.

\begin{figure}[htbp]
\centering
\resizebox{.97\linewidth}{!}{%
\begin{tikzpicture}[
  >=stealth, font=\small,
  vertex/.style={circle,draw,fill=white,inner sep=0pt,minimum size=5.5mm},
  terminal/.style={vertex,minimum size=6.5mm,fill=black!3},
  unused/.style={draw=black!30,text=black!47,fill=white},
  cost/.style={fill=white,inner sep=1.1pt,font=\footnotesize},
  link/.style={->,line width=.7pt}]
  \foreach \i/\offset/\z/\C/\avg in
    {1/0/1/4/4,2/5.2/3/6/2,3/10.4/4/12/3}{
    \begin{scope}[xshift=\offset cm]
      \ifnum\i=2
        \colorlet{treeink}{teal!60!black}
        \node[treeink] at (0,1.74) {Budget $B_2$ \textbf{(chosen)}};
      \else
        \colorlet{treeink}{black!84}
        \node at (0,1.74) {Budget $B_{\i}$};
      \fi
      \node[vertex,draw=treeink,text=treeink] (r) at (0,1.05) {$r$};
      \node[vertex,draw=treeink,text=treeink] (u) at (0,0) {$u$};
      \draw[link,treeink] (r) -- node[cost,right=1pt] {$3$} (u);
      \foreach \j/\w in {1/1,2/1,3/1,4/6}{
        \ifnum\j>\z
          \node[terminal,unused] (t) at ({1.18*(\j-2.5)},-1.5) {$t_{\j}$};
          \draw[link,black!27,densely dashed] (u) --
             node[pos=.58,cost,text=black!46] {$\w$} (t);
        \else
          \node[terminal,draw=treeink,text=treeink,fill=treeink!6] (t) at ({1.18*(\j-2.5)},-1.5) {$t_{\j}$};
          \draw[link,treeink] (u) -- node[pos=.58,cost] {$\w$} (t);
        \fi
      }
      \node[text=treeink] at (0,-2.44) {$C/z=\C/\z=\avg$};
    \end{scope}
  }
  \foreach \x in {2.6,7.8} \draw[black!16] (\x,1.93) -- (\x,-2.68);
\end{tikzpicture}%
}
\caption{Three candidate trees in one iteration. Solid edges show the
trees returned in the original graph. The middle tree minimizes
the cost per new terminal, leaving only $t_4$ to be reached.}
\label{fig:mmda-iteration}
\end{figure}
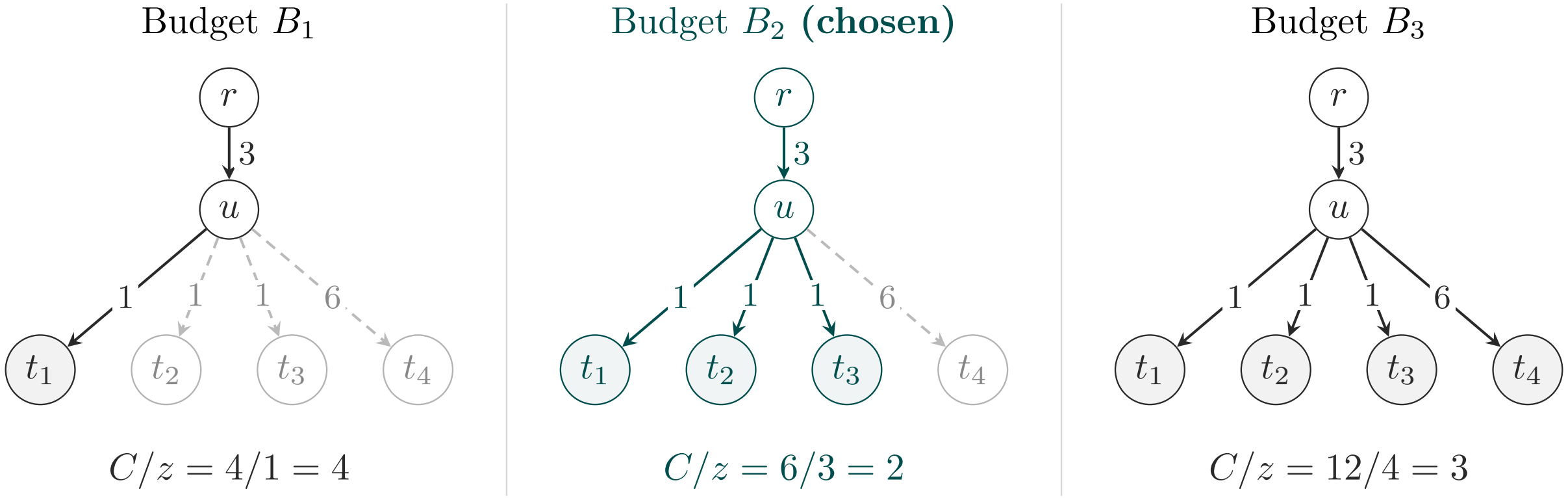

While at least two terminals remain unreachable from
$r$ in the current subgraph, let $k$ be their number
and perform the following steps.
\begin{enumerate}
    \item For each $B\in\mathcal B_k$, construct the
    auxiliary layered graph for budget $B$ as described
    above. Skip the graph if no path from $r$ reaches
    the last layer. Otherwise, retain only vertices
    lying on such paths.

    \item Run $\mathcal A$ on each retained graph.
    Let $b$ be the branching factor of the returned tree.
    Prune it so that every vertex before the last layer
    has exactly $b$ children.

    Replace each edge from a copy of $u$ to a copy of $v$
    by a shortest directed path from $u$ to $v$ in $G$.
    The candidate for budget $B$ is the spanning tree
    obtained by a directed search from $r$ in the union
    of these paths.

    \item For each candidate, let $C$ be its total cost
    and $z$ the number of remaining terminals it contains,
    counting both leaves and internal vertices. Add the edges
    of a candidate minimizing $C/z$ to the current
    subgraph (Figure~\ref{fig:mmda-iteration}).
\end{enumerate}

If one terminal remains, add a shortest directed path
from $r$ to it in $G$. Finally, return a spanning tree
of the resulting subgraph rooted at $r$.

\subsection{Analysis of a single iteration}
\label{sec:mmda-iteration}

Let $\operatorname{OPT}$ be the cost of an optimal Steiner
tree for the original instance. Fix an iteration with
$k\geq 2$ remaining terminals. We compare the cost per
newly reached terminal with $\operatorname{OPT}/k$.

A path from $r$ to the last layer is a $1$-tree.
Hence $\mathcal A$ returns a tree of positive branching
factor on every graph retained in Step~1, so $z\geq 1$
for every candidate.

Since Step~3 minimizes $C/z$, it suffices to bound this
ratio for one candidate. We consider the layered graph
for $B=\operatorname{OPT}$, which Step~1 constructs even
if $\operatorname{OPT}\notin\mathcal B_k$. We first bound
the branching factor attainable in this graph.

\begin{lemma}[Lower bound on the MMDA optimum]
    \label{lem:dst-to-tree}
    If a tree rooted at $r$ in $G$ reaches all $k$
    remaining terminals at cost at most $B$, then the
    layered graph for budget $B$ contains a $q$-tree.
\end{lemma}

\begin{proof}
    Fix such a tree $T$. We build the $q$-tree from the
    leaves up, repeatedly grouping $q$ roots under a common
    parent. We start with the $kL$ terminal copies as
    single-vertex trees. Since $kL\geq 2q^h$
    by~\eqref{eq:mmda-leaves} and we need only $q^h$ leaves,
    we can discard up to $q^h$ leaves in incomplete groups.

    To find roots that can share a parent, take a depth-first
    tour of $T$ starting at $r$, ignoring edge directions.
    Each traversal takes time equal to the cost of the edge,
    so the tour lasts at most $2B$. Give each copy of a
    vertex of $T$ the time at which the tour first visits
    that vertex.

    Suppose $q$ roots in layer $i+1$, where $1\leq i<h$,
    have first-visit times in an interval of length $D_i$.
    Let $u$ be the lowest common ancestor in $T$ of the
    vertices they represent. The portion of the tour
    between the first and last of these visits connects
    all these vertices. It therefore traverses every edge
    on the paths from $u$ to them, possibly in reverse.
    Each such path is directed away from $u$ in $T$ and
    costs at most $D_i$. Thus any copy of $u$ in layer $i$
    can serve as a common parent.

    For $i=h-1,\ldots,1$, partition the tour into consecutive
    intervals of length $D_i$, shortening the last if needed.
    Use a single interval if the tour has duration zero.
    Assign each current root in layer $i+1$ to the interval
    containing its first-visit time, breaking ties to the left.

    Within each interval, form as many groups of $q$ roots
    as possible and discard the ungrouped trees. For each
    group, join a fresh copy of its lowest common ancestor
    in layer $i$ to its $q$ roots (Figure~\ref{fig:mmda-grouping}).
    There are at most $kL$ groups per layer, so we have
    enough copies even if all groups use the same ancestor.
    At the next step we use the first-visit times of the
    new parents.

    \begin{figure}[htbp]
        \centering
        \resizebox{.96\linewidth}{!}{%
        \begin{tikzpicture}[
            >=stealth, font=\small,
            dot/.style={circle,draw,inner sep=0pt,minimum size=5.5pt},
            kept/.style={dot,draw=teal!55!black,fill=teal!65!black},
            lost/.style={dot,draw=black!75,fill=white,semithick}]
            \node[anchor=east] at (-.28,1.12) {Layer $i$};
            \node[anchor=east] at (-.28,0) {Layer $i+1$};
            \draw[->,black!65] (0,0) -- (13.55,0);
            \foreach \x in {0,5,10,13}
                \draw[black!55] (\x,.24) -- (\x,-.62);
            \foreach \x in {1.65,6.18,8.21}{
                \node[kept,minimum size=7pt] (p) at (\x,1.12) {};
                \foreach \s in {-.61,0,.61}{
                    \node[kept] (v) at (\x+\s,0) {};
                    \draw[->,semithick,teal!55!black] (p) -- (v);
                }
            }
            \foreach \x in {3.43,4.18,9.48,10.66,12.15}
                \node[lost] at (\x,0) {};
            \foreach \a/\b/\len in {0/5/{D_i},5/10/{D_i},10/13/{\leq D_i}}
                \draw[<->,black!75] (\a,-.46) --
                    node[fill=white,inner sep=3pt] {$\len$} (\b,-.46);
            \node at (6.5,-1.03) {Time of first visit in the depth-first tour};
        \end{tikzpicture}%
        }
        \caption{Three intervals for $q=3$. Each triple gets its own
        copy of its lowest common ancestor. Open circles mark discarded
        roots. Only the lower row is ordered by time.}
        \label{fig:mmda-grouping}
    \end{figure}
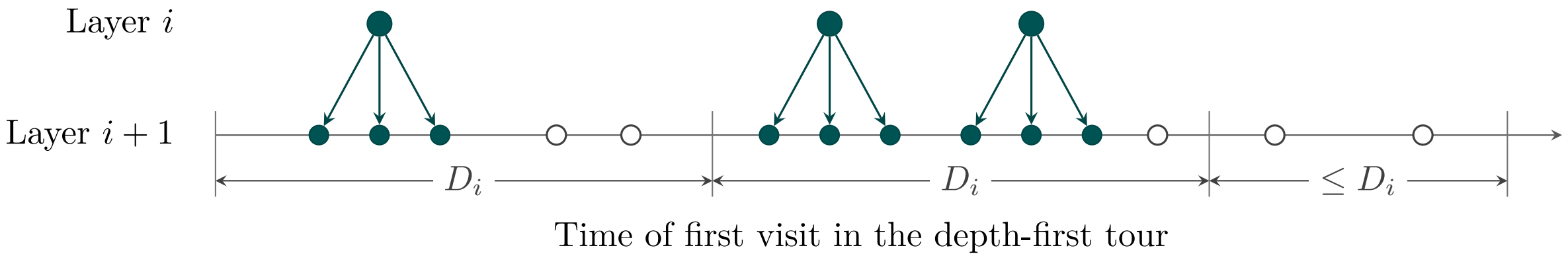

    We now count the discarded leaves. At step $i$, each
    interval loses at most $q-1$ trees, each with exactly
    $q^{h-i-1}$ leaves. For $B>0$, the number of intervals
    is at most $1+2B/D_i=1+\tfrac14(2q/3)^i$. The latter
    bound also holds for $B=0$, when we use one interval.
    Thus step $i$ discards at most
    \[
        (q-1)q^{h-i-1}\bigl(1+\tfrac14(2q/3)^i\bigr)
        \leq q^{h-i}-q^{h-i-1}
             +\frac{q^h}{4}\left(\frac23\right)^i
    \]
    leaves. The differences telescope when we sum over
    $i=1,\ldots,h-1$, so the total loss is at most
    \[
        q^{h-1}+\frac{q^h}{4}
        \sum_{i=1}^{\infty}\left(\frac23\right)^i
        =q^{h-1}+\frac{q^h}{2}\leq q^h,
    \]
    where the last inequality uses $q\geq 2$.

    At least $q^h$ leaves remain. Each tree rooted in
    layer $1$ has exactly $q^{h-1}$ leaves, so there are
    at least $q$ such trees. Their roots represent vertices
    of $T$ at directed distance at most $B\leq D_0$ from
    $r$. Joining $r$ to any $q$ of these roots completes
    the $q$-tree.
\end{proof}

Applying Lemma~\ref{lem:dst-to-tree} to an optimal Steiner
tree gives a $q$-tree in the graph for $B=\operatorname{OPT}$.
Every vertex of this $q$-tree lies on a path from $r$ to
the last layer, so it survives Step~1. Consequently,
$\mathcal A$ returns a tree of branching factor $b\geq q/\rho$
on this graph.

The returned tree may use copies of vertices outside the
optimal Steiner tree, so expanding its edges may cost
more than $\operatorname{OPT}$. We use the branching
guarantee twice. It tells us how many distinct terminals
the leaves must represent and how many leaves share
the cost of each path. The most expensive paths are
allowed near the root, where they serve the most leaves.

\begin{lemma}[Cost per newly reached terminal]
    \label{lem:tree-to-dst}
    The tree selected in Step~3 reaches $z\geq 1$ new
    terminals at cost $C$ satisfying
    \[
        \frac{C}{z}\leq
        192k^{1/h}\rho^{h-1}\frac{\operatorname{OPT}}{k}.
    \]
\end{lemma}

\begin{proof}
    After pruning, the $b$-tree has exactly $b^h$ leaves.
    Since each terminal has only $L$ copies, the corresponding
    candidate reaches at least $b^h/L$ distinct remaining
    terminals.

    The cost of this candidate is at most the sum of the
    costs of the paths used in Step~2. Divide the cost of
    each path equally among the leaves below the corresponding
    edge. An edge from layer $i$ to layer $i+1$ has
    $b^{h-i-1}$ leaves below it and costs at most $D_i$
    to replace. Since $b\geq q/\rho$, the charge to each
    of these leaves is at most
    \[
        \frac{D_i}{b^{h-i-1}}
        \leq 8\operatorname{OPT}
            \left(\frac{3}{2q}\right)^i
            \left(\frac{\rho}{q}\right)^{h-i-1}
        =8\operatorname{OPT}
            \left(\frac{\rho}{q}\right)^{h-1}
            \left(\frac{3}{2\rho}\right)^i.
    \]
    Each leaf receives one charge per layer. Since
    $3/(2\rho)\leq 3/4$, the total charge per leaf is at
    most $32\operatorname{OPT}(\rho/q)^{h-1}$.

    Summing over the $b^h$ leaves and dividing by the
    lower bound $b^h/L$ on the number of distinct terminals,
    we obtain a cost per newly reached terminal of at most
    \[
        32L\operatorname{OPT}\left(\frac{\rho}{q}\right)^{h-1}
        \leq 96q\rho^{h-1}\frac{\operatorname{OPT}}{k}
        \leq 192k^{1/h}\rho^{h-1}\frac{\operatorname{OPT}}{k},
    \]
    where we used $L\leq 3q^h/k$ from~\eqref{eq:mmda-leaves}
    and $q\leq 2k^{1/h}$. Step~3 selects a tree whose
    ratio is at most that of this candidate.
\end{proof}

\subsection{Approximation ratio and running time}
\label{sec:mmda-proof}

\begin{proof}[Proof of Theorem~\ref{thm:dst-to-mmda}]
    We relate the cost of each iteration to the decrease
    in $k^{1/h}$. When Step~3 reduces the number of
    remaining terminals from $k$ to $k-z$, concavity of
    $x^{1/h}$ gives
    \[
        k^{1/h}-(k-z)^{1/h}
        \geq \frac{z}{h}k^{1/h-1}.
    \]
    Multiplying the bound in Lemma~\ref{lem:tree-to-dst}
    by $z$ and applying this inequality, we obtain
    \[
        C\leq 192h\rho^{h-1}\operatorname{OPT}
        \bigl(k^{1/h}-(k-z)^{1/h}\bigr).
    \]
    If one terminal remains after the loop, we count the
    shortest path from $r$ to it as a final iteration.
    Its cost is at most $\operatorname{OPT}$, so the same
    bound holds with $k=z=1$.

    Since $z\geq 1$, the algorithm reaches all terminals
    in at most $K$ iterations. When we sum the cost bounds,
    the differences telescope as $k$ decreases from at
    most $K$ to zero. The output tree is contained in the
    union of the trees and paths added, so its cost is at most
    \[
        192hK^{1/h}\rho^{h-1}\operatorname{OPT}.
    \]

    Each iteration with $k\geq 2$ makes at most
    $|\mathcal B_k|\leq 1+h|V|^2$ calls to $\mathcal A$.
    To bound the size of each instance, observe that
    \eqref{eq:mmda-leaves} and $q\leq 2k^{1/h}$ give
    \[
        kL\leq 3q^h\leq 3\cdot 2^h k\leq 6K^2,
    \]
    since $k\leq K$ and $h\leq\lceil\log_2 K\rceil$.
    Thus each layered graph has at most $1+6hK^2|V|$
    vertices. The budget thresholds have polynomial
    encoding length since $q\leq K$ and $h=O(\log K)$.
    All work outside the calls to $\mathcal A$ therefore
    takes polynomial time with an exponent independent of $h$.
\end{proof}

\section{Hardness of Santa Claus and Scheduling
on Unrelated Machines}
\label{sec:consequences}

We are now ready to prove Theorem~\ref{thm:main}.
We first combine our hardness result for Directed
Steiner Tree with Theorem~\ref{thm:dst-to-mmda}
to establish the hardness of MMDA. The hardness
of Santa Claus and scheduling on unrelated machines
then follows from the known reductions stated in
Theorem~\ref{thm:mmda-reductions}.

\subsection{Hardness of Max-Min Degree Arborescence}

Recall that the approximation guarantee of
Theorem~\ref{thm:dst-to-mmda} depends on the depth
$h$ of the resulting MMDA instances. We first
determine the guarantee obtained by an appropriate
choice of $h$.

\begin{lemma}\label{lem:mmda-approximation}
    A polynomial-time polylogarithmic approximation
    algorithm for single-source layered MMDA yields
    a polynomial-time approximation algorithm for
    Directed Steiner Tree with approximation ratio
    \[
        2^{O(\sqrt{\log N\log\log N})},
    \]
    where $N$ denotes the encoding size of the
    Directed Steiner Tree instance.
\end{lemma}

\begin{proof}
    Consider an instance of Directed Steiner Tree
    with $K\geq 2$ terminals and encoding size $N$.

    Since the MMDA instances constructed in
    Theorem~\ref{thm:dst-to-mmda} have size
    polynomial in $N$, the assumed algorithm
    achieves an approximation ratio
    $\rho=(\log N)^{O(1)}$ on these instances.

    By Theorem~\ref{thm:dst-to-mmda}, for every
    $1\leq h\leq\lceil\log K\rceil$, we obtain
    an approximation ratio of
    \[
        O\left(hK^{1/h}\rho^{h-1}\right).
    \]
    Taking logarithms, the two main contributions
    to the approximation ratio are
    \[
        \frac{\log K}{h}
        \qquad\text{and}\qquad
        (h-1)\log\rho=O(h\log\log N).
    \]

    We balance these terms by choosing
    \[
        h=\left\lceil
        \sqrt{\frac{\log K}{\log\log N}}
        \right\rceil.
    \]
    For sufficiently large $N$, this choice satisfies
    $1\leq h\leq\lceil\log K\rceil$.

    Since $K\leq N$, we obtain
    \begin{align*}
        \log\left(hK^{1/h}\rho^{h-1}\right)
        &=\log h+\frac{\log K}{h}
          +(h-1)\log\rho\\
        &=O\left(\sqrt{\log N\log\log N}\right).
    \end{align*}

    Finally, the resulting algorithm runs in
    polynomial time, since the reduction makes
    polynomially many calls on instances of
    polynomial size, with polynomial degrees
    independent of $h$.
\end{proof}

We can now establish the hardness of MMDA by
combining Lemma~\ref{lem:mmda-approximation}
with Theorem~\ref{thm:dst-hardness}.

\begin{corollary}\label{cor:mmda-hardness}
    Assuming Almost-ETH, single-source layered
    MMDA admits no 
    polynomial-time
    polylogarithmic approximation.
\end{corollary}

\begin{proof}
    Suppose otherwise. By
    Lemma~\ref{lem:mmda-approximation}, Directed
    Steiner Tree admits a 
    polynomial-time
    approximation algorithm with approximation ratio
    \[
        2^{O(\sqrt{\log N\log\log N})}.
    \]
    Since
    \[
        \sqrt{\log N\log\log N}
        =o\left(
        \left(\frac{\log N}{\log\log N}\right)^{5/9}
        \right),
    \]
    this contradicts Theorem~\ref{thm:dst-hardness}.
\end{proof}

\subsection{Proof of the main theorem}

\begin{proof}[Proof of Theorem~\ref{thm:main}]
    The first statement follows directly from
    Theorem~\ref{thm:dst-hardness}.

    By Theorem~\ref{thm:mmda-reductions}, a
    polynomial-time polylogarithmic approximation
    for Santa Claus yields a polynomial-time
    polylogarithmic approximation for MMDA,
    contradicting Corollary~\ref{cor:mmda-hardness}.

    Finally, suppose that makespan minimization
    on unrelated machines admits a polynomial-time
    $(2-\epsilon)$-approximation for some constant
    $\epsilon>0$. Setting
    $\rho=\max\{2,1/\epsilon\}$, we have
    \[
        2-\epsilon\leq 2-\frac{1}{\rho}.
    \]
    By Theorem~\ref{thm:mmda-reductions}, this
    yields a polynomial-time $\rho$-approximation
    for MMDA, again contradicting
    Corollary~\ref{cor:mmda-hardness}.
\end{proof}

\section{Running time and approximation}
\label{sec:tradeoff}

By varying the parameters of our reduction to
Directed Steiner Tree, we obtain the following
tradeoff between running time and approximation
ratio. We defer its proof to Appendix~\ref{app:tradeoff}.

\begin{theorem}\label{thm:tradeoff}
    Assume Almost-ETH. Fix constants $p\geq 1$ and
    $0\leq\beta<1$, and let $\rho(N)\geq 2$ satisfy
    $\log\rho(N)=O((\log N)^\beta)$, where $N$ is
    the input length.

    The following statements hold for 
    algorithms running in time $2^{O((\log N)^p)}$.
    \begin{enumerate}
        \item If $p+\beta<5/3$, Directed Steiner Tree
        admits no $\rho(N)$-approximation, even on
        acyclic digraphs.

        \item If $2p+\beta<7/3$, neither MMDA nor
        Santa Claus admits a $\rho(N)$-approximation,
        and minimizing makespan on unrelated machines
        admits no $(2-1/\rho(N))$-approximation.
    \end{enumerate}
\end{theorem}

In particular, a polylogarithmic approximation
requires $p\geq 5/3$ for Directed Steiner Tree
and $p\geq 7/6$ for MMDA and Santa Claus.

The stronger hardness results stated in the
introduction follow directly from this tradeoff.

\begin{proof}[Proof of Theorem~\ref{thm:stronger-results}]
    Fix $0<c<1/9$ and apply
    Theorem~\ref{thm:tradeoff} with $p=1+c$,
    $\beta=c$ and $\rho(N)=2^{(\log N)^c}$.
    Both conditions hold since
    \[
        p+\beta=1+2c<5/3
        \qquad\text{and}\qquad
        2p+\beta=2+3c<7/3.
    \]
    The result follows from
    $N^{(\log N)^c}=2^{(\log N)^{1+c}}$.
\end{proof}

\section{Concluding Remarks}
\label{sec:concluding}

We establish hardness of approximation for Directed Steiner Tree, Max-Min Degree Arborescence, Santa Claus, and makespan minimization on unrelated machines. A variant of our Directed Steiner Tree construction yields an analogous hardness result, with comparable parameters, for node-weighted Group Steiner Tree on undirected graphs. The latter problem is an easier problem since it admits a simple reduction to Directed Steiner Tree. We omit the proof for brevity.

\section*{AI disclosure}

We used Astra 6.2 and 6.3 extensively in the mathematical
research and writing of this paper. The work grew out of an earlier
project on node-weighted Group Steiner Tree in which we used Astra 6.2
to explore approximation algorithms. In that project, we reduced the problem, up to polylogarithmic
factors, to collecting as many distinct leaf colors as possible
in an unweighted rooted tree. At each internal vertex, one selects
a prescribed number of children from one of several possibly
overlapping sets.

In the course of
that research, Astra 6.3 found the hardness reduction for
Directed Steiner Tree. We then simplfieid the solution and asked Astra 6.3 to find applications to other problems. This lead to the arguments for Santa Claus and makespan minimization on
unrelated machines, which were later developed into the
reduction from Directed Steiner Tree to Max-Min Degree Arborescence.

We also used Astra 6.3 to formalize selected lemmas in Lean and
to assist in revising the manuscript. The authors subsequently
made substantial changes to the manuscript, carefully checked
the mathematical arguments, and take full responsibility for
the contents of the paper.

\bibliographystyle{plain}
\bibliography{bib}

\appendix
\section{Proof of the tradeoff theorem}
\label{app:tradeoff}

We first establish the tradeoff for Directed
Steiner Tree and then transfer it to the remaining
problems using our reduction to MMDA.

\subsection{Directed Steiner Tree}

We revisit our reduction to Directed Steiner Tree,
allowing the number $d$ of variable sets and the
length $t$ of the clause lists to vary. The choice
$\alpha=9/10$ below recovers the parameters used
in the proof of Theorem~\ref{thm:dst-hardness}.

\begin{lemma}\label{lem:parameterized-gap}
    For every fixed rational $\alpha\in(3/5,1)$,
    our reduction from bounded-occurrence gap
    $3$-SAT with $m$ clauses produces an acyclic
    Directed Steiner Tree instance with an
    approximation gap of at least
    \[
        2^{\Omega(m^{5\alpha/3-1})}.
    \]
    Both the encoding size and the construction
    time are at most $2^{O(m^\alpha\log m)}$.
\end{lemma}

\begin{proof}
    Set
    \[
        d=\left\lceil m^{1-\alpha}\right\rceil
        \qquad\text{and}\qquad
        t=\left\lceil m^{5\alpha/3-1}\right\rceil.
    \]
    Since $3/5<\alpha<1$, for all sufficiently
    large $m$ we have
    \[
        2\leq d\leq m,
        \qquad J\leq t\leq m,
        \qquad \log d=o(t).
    \]
    Thus, Lemma~\ref{lem:completeness} and the
    case $z=K$ of Lemma~\ref{lem:soundness}
    give an approximation gap of at least
    \[
        \frac{F}{d}
        =\frac{2^{\lfloor t/(8g)\rfloor}}{d}
        =2^{\Omega(t)}
        =2^{\Omega(m^{5\alpha/3-1})}.
    \]

    It remains to bound the size of the construction.
    Recall that
    \begin{align*}
        R\ell
        &=O\left((t/d+J)\min\{t,dJ\}\right)\\
        &=O(tJ)
        =O(t\log m),
    \end{align*}
    where we bound the minimum by $dJ$ in the
    first term and by $t$ in the second.

    Moreover, since
    $a=O((m/d)^{1/3})=O(m^{\alpha/3})$, we have
    $a^3=O(m^\alpha)$ and
    \[
        dat
        =O\left(
            m^{1-\alpha+\alpha/3+5\alpha/3-1}
        \right)
        =O(m^\alpha).
    \]

    By Claim~\ref{cl:construction-size}, both
    the encoding size and the construction time
    are therefore at most
    \[
        2^{O(a^3+t\log m+daR\ell)}
        =2^{O(m^\alpha\log m)}.
        \qedhere
    \]
\end{proof}

We now choose $\alpha$ large enough that the gap
exceeds the approximation ratio, but small enough
that the resulting algorithm for $3$-SAT
contradicts Almost-ETH.

\begin{lemma}\label{lem:dst-tradeoff}
    Assuming Almost-ETH, a 
    $2^{O((\log N)^\beta)}$-approximation for
    Directed Steiner Tree on acyclic digraphs
    running in time $2^{O((\log N)^p)}$
    requires $p+\beta\geq 5/3$.
\end{lemma}

\begin{proof}
    Suppose such an algorithm exists and
    $p+\beta<5/3$. Choose a rational constant
    $\alpha$ satisfying
    \[
        \frac{1}{5/3-\beta}<\alpha<\frac{1}{p}.
    \]
    Since $p\geq 1$ and $\beta\geq 0$, we have
    $\alpha\in(3/5,1)$.

    The first inequality gives
    $\alpha\beta<5\alpha/3-1$. Hence, on the
    instances of Lemma~\ref{lem:parameterized-gap},
    the logarithm of the approximation ratio
    is at most
    \[
        O((\log N)^\beta)
        =O\left(m^{\alpha\beta}(\log m)^\beta\right)
        =o(m^{5\alpha/3-1}).
    \]

    For sufficiently large $m$, the approximation
    ratio is therefore smaller than $F/d$.
    We distinguish the two cases by checking
    whether the returned solution has cost
    strictly less than $F$. Instances with a
    bounded number of clauses can be solved
    by exhaustive search.

    Including the construction of the instance,
    the total running time is at most
    \[
        2^{O(m^\alpha\log m)}
        +2^{O((\log N)^p)}
        \leq 2^{m^{\alpha p+o(1)}}.
    \]

    The second inequality gives $\alpha p<1$.
    Choose a rational constant $\gamma>0$
    sufficiently small that
    \[
        (1+3\gamma)\alpha p<1.
    \]

    Given a $3$-CNF formula on $n$ variables,
    we apply the sparsification lemma~\cite[Lemma~11]{Man26} with
    $s=\lceil n^\gamma\rceil$, followed by
    applying the PCP theorem in \cite{Din07} on each resulting
    formula. Up to polynomial factors in the
    input length, we obtain at most
    $2^{O(n^{1-\gamma})}$ instances of gap
    $3$-SAT, each with at most
    $n^{1+3\gamma+o(1)}$ clauses.

    Solving all these instances and accepting
    if at least one is satisfiable takes time
    at most
    \[
        2^{O(n^{1-\gamma})}
        \cdot 2^{n^{(1+3\gamma)\alpha p+o(1)}}
        =2^{O(n^{1-\epsilon})}
    \]
    for some constant $\epsilon>0$,
    contradicting Almost-ETH.
\end{proof}

\subsection{MMDA, Santa Claus and makespan minimization}

We next generalize Lemma~\ref{lem:mmda-approximation}
to the running times and approximation ratios
considered in Theorem~\ref{thm:tradeoff}.

\begin{lemma}\label{lem:mmda-tradeoff}
    A 
    $\rho(N)$-approximation
    for MMDA running in time $2^{O((\log N)^p)}$
    yields 
    an approximation algorithm
    for Directed Steiner Tree with approximation
    ratio
    \[
        2^{O((\log N)^{(1+\beta)/2})}
    \]
    within the same running-time bound.
\end{lemma}

\begin{proof}
    Consider a Directed Steiner Tree instance
    of encoding size $N$ with $K\geq 2$ terminals.
    The case $K=1$ can be solved by computing
    a shortest path.

    Apply Theorem~\ref{thm:dst-to-mmda} for
    every admissible depth and keep the cheapest
    solution. Since the number and size of the
    MMDA instances are polynomial in $N$, the
    approximation ratio on each instance is at
    most $2^{O((\log N)^\beta)}$, and the total
    running time remains $2^{O((\log N)^p)}$.

    In particular, consider the depth
    \[
        h=\min\left\{
            \lceil\log K\rceil,
            \left\lceil
                (\log N)^{(1-\beta)/2}
            \right\rceil
        \right\}.
    \]

    By Theorem~\ref{thm:dst-to-mmda}, the
    logarithm of the resulting approximation
    ratio is at most
    \begin{align*}
        &O\left(
            \log(2h)+
            \frac{\log K}{h}
            +h(\log N)^\beta
        \right)\\
        &\qquad =
        O\left((\log N)^{(1+\beta)/2}\right),
    \end{align*}
    where we use $\log K\leq\log N$ and the
    fact that $\log K/h\leq 1$ whenever
    $h=\lceil\log K\rceil$.
\end{proof}

We can now complete the proof of the tradeoff
theorem.

\begin{proof}[Proof of Theorem~\ref{thm:tradeoff}]
    The first statement follows from
    Lemma~\ref{lem:dst-tradeoff}.

    For the second statement, suppose that
    $2p+\beta<7/3$. By
    Lemma~\ref{lem:mmda-tradeoff}, a
    $\rho(N)$-approximation for MMDA within
    the stated running time would contradict
    Lemma~\ref{lem:dst-tradeoff}, since
    \[
        p+\frac{1+\beta}{2}<\frac53.
    \]

    Finally, consider the reductions of
    Theorem~\ref{thm:mmda-reductions}.
    Let $q>0$ be the optimal degree of an MMDA
    instance of encoding size $N$, and let $M$
    denote the encoding size of the corresponding
    Santa Claus or scheduling instance.

    The Santa Claus instance has optimum at
    least $q$. Thus, a $\rho(M)$-approximation
    yields a tree of degree at least $q/\rho(M)$.

    Similarly, the scheduling instance admits
    a makespan of at most $q$. A
    $(2-1/\rho(M))$-approximation therefore
    yields a tree of degree at least
    \[
        2q-\left(2-\frac{1}{\rho(M)}\right)q
        =\frac{q}{\rho(M)}.
    \]

    Since $q$ is unknown, we try every possible
    degree up to the out-degree of the root
    and keep the best tree found.

    Both $M$ and the number of calls are
    polynomial in $N$. Consequently, either
    algorithm yields an MMDA approximation
    with ratio $2^{O((\log N)^\beta)}$ in
    time $2^{O((\log N)^p)}$, a contradiction.
\end{proof}
\end{document}